\documentclass[pdflatex,sn-nature]{sn-jnl}

\usepackage{graphicx}
\usepackage{amsmath,amssymb,amsfonts}
\usepackage{amsthm}
\usepackage{mathrsfs}
\usepackage{booktabs}
\usepackage{tabularx}
\usepackage{multirow}
\usepackage{xcolor}
\usepackage[title]{appendix}%

\usepackage{textcomp}
\usepackage{url}
\usepackage{manyfoot}%
\usepackage[normalem]{ulem}
\usepackage{algorithm}%
\usepackage{algorithmicx}%
\usepackage{algpseudocode}%
\usepackage{listings}%

\usepackage[T1]{fontenc}
\renewcommand{\rmdefault}{ptm} % Times / Nimbus Roman text

\let\snOriginalNormalSize\normalsize
\renewcommand{\normalsize}{\snOriginalNormalSize\fontsize{12}{24}\selectfont}
\normalsize

\renewcommand{\Titlefont}{\normalfont\fontsize{20.74}{25}\selectfont\centering}
\renewcommand{\Authorfont}{\normalfont\fontsize{14.4}{18}\selectfont\centering}
\renewcommand{\addressfont}{\normalfont\fontsize{12}{18}\selectfont\centering}
\renewcommand{\abstractfont}{\normalfont\fontsize{12}{24}\selectfont
  \leftskip=29.3pt\rightskip=29.3pt\parfillskip=0pt plus 1fil}
\renewcommand{\sectionfont}{\normalfont\bfseries\fontsize{17.28}{21}\selectfont\raggedright}
\renewcommand{\figurecaptionfont}{\normalfont\fontsize{12}{14.5}\selectfont}

\AddToHook{cmd/printabstract/before}{\clearpage}

\renewcommand{\abstractheadfont}{%
  \normalfont\fontsize{14}{18}\selectfont\bfseries\centering}

\renewcommand{\keywordfont}{%
  \normalfont\fontsize{12}{14.5}\selectfont
  \leftskip=29.3pt\rightskip=29.3pt\parfillskip=0pt plus 1fil}

\begin{document}

\title[Laser-threshold readout for organic spin magnetometry]{Monolithic laser-threshold magnetometry based on molecular spins}

\author[1,2,3]{\fnm{Minna} \sur{Zhang}}
\author*[1,2,3]{\fnm{Hao} \sur{Wu}}\email{hao.wu@bit.edu.cn}
\author[1,2,3]{\fnm{Xuri} \sur{Yao}}
\author[1,2,3]{\fnm{Qiuhong} \sur{Luo}}
%\author[5]{\fnm{Mark} \sur{Oxborrow}}
\author[1,2,3]{\fnm{Qing} \sur{Zhao}}%\email{qzhaoyuping@bit.edu.cn}

\affil[1]{\orgdiv{Center for Quantum Technology Research, Key Laboratory of Advanced Optoelectronic Quantum Architecture and Measurements (MOE)}, \orgname{School of Physics, Beijing Institute of Technology}, \orgaddress{\city{Beijing}, \postcode{100081}, \country{China}}}
\affil[2]{\orgdiv{Center for Interdisciplinary Science of Optical Quantum and NEMS Integration, State Key Laboratory of Chips and Systems for Advanced Light Field Display}, \orgname{School of Physics, Beijing Institute of Technology}, \orgaddress{\city{Beijing}, \postcode{100081}, \country{China}}}
\affil[3]{\orgdiv{Beijing Key Laboratory of Quantum Matter State Control and Ultra-Precision Measurement Technology}, \orgname{School of Physics, Beijing Institute of Technology}, \orgaddress{\city{Beijing}, \postcode{100081}, \country{China}}}

\abstract{\normalfont\unboldmath

Optically addressable solid-state spins offer a route to quantum-limited magnetometry under ambient conditions, but finite fluorescence readout fidelity hinders the approach to the ultimate sensitivity in practice. Laser-threshold magnetometry (LTM) is promising to overcome the constraint via the optical readout contrast boosting across the threshold and the spatial confinement of the photon collection. However, existing implementations have largely relied on external lasers or auxiliary gain media, as harnessing intrinsic lasing directly from the spin systems remains challenging.  Here we propose a monolithic, external-cavity-free laser-threshold magnetometer based on pentacene-doped \textit{p}-terphenyl, uniting optically addressable molecular spins, optical gain, and self-cavity feedback within a single crystal. Our numerical analysis reveals the criticality of LTM that the near-threshold pumping would significantly enhance the readout contrast to unity, leading to an optimal DC sensitivity of 2.97 fT/$\sqrt{{\textrm{Hz}}}$ with a relatively narrow dynamic range of 10 nT. The sensitivity and dynamic range can be balanced for applicability by tuning the optical pumping slightly above the threshold, which unlocks a sub-picotesla sensitivity of $\sim$0.25 pT/$\sqrt{\textrm{Hz}}$ with a dynamic range of 80~$\mu$T. These results bridge molecular spin dynamics and self-cavity lasing, establishing the foundation for compact, all-organic laser-threshold magnetometers.

}

%\keywords{molecular spins, quantum sensing, magnetometry, lasing}

\maketitle

%Introduction
\section{Introduction}\label{sec:introduction}
Precise magnetic-field measurements are critical for nuclear magnetic resonance~\cite{savukovNMRDetectionAtomic2005}, mineral exploration~\cite{nabighianHistoricalDevelopmentMagnetic2005,eventovApplicationsMagneticMethods1997}, gravitational-wave searches~\cite{janssensCorrelated11000HzMagnetic2023}, and biomagnetic sensing~\cite{alemFetalMagnetocardiography2015,botoMovingMagnetoencephalography2018}. Optically addressable solid-state spins, especially the negatively charged nitrogen-vacancy (NV) centers in diamond, have enabled %permit electronic-state initialization, manipulation and readout under ambient conditions. In diamond, nitrogen-vacancy (NV) centres use these properties for room-temperature 
nanoscale magnetic imaging and subpicotesla sensitivity under ambient conditions~\cite{balasubramanianNanoscaleImagingMagnetometry2008,staudacherNuclearMagneticResonance2013,barrySensitivityOptimization2020,wolfSubpicoteslaDiamond2015,xie2021hybrid}. Towards quantum-limited sensitivity, enlarging the number of effective sensors employing the ensemble NV spins has become a promising approach~\cite{barrySensitivityOptimization2020}, while the elevated fluorescence background produced by the inactive spins could compromise the optical readout contrast\cite{rondin2014magnetometry}. In the meantime, the lack of directionality of fluorescence restricts the efficiency of photo-collection, therefore requiring complex optical structural designs of diamond~\cite{10.1063/1.3519847,clevenson2015broadband,kumar2025emission}. %measurements have reached a photon-shot-noise-limited ac sensitivity of $0.9~\mathrm{pT}/\sqrt{\mathrm{Hz}}$ at $20~\mathrm{kHz}$~\cite{wolfSubpicoteslaDiamond2015}. Closed-loop frequency tracking has also combined an approximately $4~\mathrm{mT}$ measured dynamic range with an approximately $1~\mathrm{nT}/\sqrt{\mathrm{Hz}}$ sensitivity~\cite{clevensonRobustHighDynamicRange2018}. For fluorescence readout, finite spin-dependent contrast and photon-collection efficiency remain constraints alongside spin-projection noise and photon shot noise~\cite{barrySensitivityOptimization2020}.

Laser-threshold magnetometry (LTM)~\cite{jeskeLaserThresholdMagnetometry2016} is an emerging route to enhance readout fidelity in NV spin-ensemble magnetometers. Under magnetic field variations, it exploits the spin-dependent changes in gain to shift the laser threshold of NV centers, and thus producing drastic differences in the coherent optical outputs. Simultaneously, directional laser emission also facilitates photon collection. Although the seminal proposal predicted intriguing femitotesla sensitivities for both DC and AC magnetometry, the physical implementation of the NV laser so far has remained limited and demanding~\cite{savvinNVDiamondLaser2021}, which requires the picosecond-pulse pumping and suffers from the gain saturation caused by the charge conversion of NV centers under intense pumping. %sensitivities of $1.86$ and $3.97~\mathrm{fT}/\sqrt{\mathrm{Hz}}$, respectively, for a $1~\mathrm{mm}^{3}$ model device~\cite{jeskeLaserThresholdMagnetometry2016}. 
The stringent conditions posed for the NV lasing have led ongoing efforts shifting to the spin-controlled extrinsic lasing processes, such as absorption of the pump laser~\cite{dumeigeInfraredLaserThreshold2019,webbLaserThresholdMagnetometry2021}, amplification of the seeding laser~\cite{hahlMagneticfielddependentStimulatedEmission2022}, and gain assistance by the auxiliary active media~\cite{lindnerDualmediaLaserSystem2024}. Relying on the intrinsic lasing from NV centers to realize LTM requires extensive efforts to overcome the fundamental material constraints, such as photoionization~\cite{fraczek2017laser} and induced absorption effects~\cite{raman2020amplification}.  %These advances establish spin defects as active optical media. Integrating the spins, gain and optical feedback in one crystal would bring laser-threshold readout into a simpler optical architecture.

Recently, organic molecular spins have gained growing attention for quantum information and sensing owing to their high spin density~\cite{cui2020growth} compared with inorganic color centers, comparable coherence times~\cite{tesiman2026surveying} and spin polarization~\cite{sloop1981electron}, and chemical tunability~\cite{bogatko2016molecular,ng2023move,huang2026host}. %Photoexcited molecular triplets combine optically addressable spins with high dopant density and chemical tunability. 
As a representative platform, pentacene-doped \textit{p}-terphenyl (Pc:Ptp), has demonstrated diverse capabilities ranging from masing~\cite{oxborrowRoomtemperatureSolidstateMaser2012,wangTailoringCoherentMicrowave2024}, magnetometry~\cite{wuEnhancedQuantumSensing2022,han2026ultra}, pressure, temperature and biological sensing~\cite{singhHighSensitivityPressure2025,doi:10.1126/sciadv.aeb5422} to coherent energy exchange with electromagnetic modes\cite{breezeRoomtemperatureCavityQuantum2017,wangMetastabilityinducedSolidstateQuantum2025a,2dw2-z21v,wuBenchTopCoolingMicrowave2021} at ambient conditions. Although these applications rely on the photoexcited triplet manifold of pentacene, optical initialization and readout of those triplet spins inherently engages the singlets. Beyond serving as a fluorescence channel for optically detected magnetic resonance~\cite{menaRoomTemperatureOpticallyDetected2024,singhRoomtemperatureQuantumSensing2025}, these singlet transitions can also provide strong optical gain, as highlighted by recent demonstrations of amplified spontaneous emission~\cite{wuSimultaneousCoherentRadiation2023} and self-cavity lasing~\cite{zhangRoomTemperatureSelfCavityLasing2025}. Thus, Pc:Ptp single crystals show unique properties that support magnetically sensitive triplet spins and intrinsic lasing modes simultaneously. 

Here we propose monolithic LTM that integrates molecular-spin sensing, optical gain and cavity feedback within a single Pc:Ptp crystal, which not only bypasses the aforementioned lasing bottleneck of NV-based LTM, but also eliminates the reliance of external cavities. The concept relies on the magnetic-field-dependent population transfer between the metastable triplet sublevels under a microwave drive, which alters the population restored to the singlet optical cycle, thereby shifting the self-cavity laser threshold and output. Using the experimentally available parameters, the numerical calculations successfully validate the concept and identify the advantages of the proposed LTM in terms of the criticality-enhanced sensitivity and performance flexibility. This work represents paradigm shifts in both platform and architecture of LTM and provides realistic designs towards compact molecular-spin-based LTM.  % develop a first-order mean-field model of a self-cavity laser-threshold magnetometer in Pc:Ptp. The model links vector-field-dependent Zeeman detuning to triplet redistribution and visible laser output within one crystal. We identify the field orientation that maximises the transition shift and select a bias field and microwave drive from the steepest sampled optical response. We then vary the pump to compare high-contrast readout near field compensation with sensitive differential readout on the resonance flanks, quantifying the contrast, photon-shot-noise-limited sensitivity and operating field range.
%Result
\section{Results}\label{sec:results}
%Scheme and principle
%\noindent\textbf{Scheme and principle}
\subsection{Principle and model of monolithic LTM}

\begin{figure*}[htbp!]
  \centering
  \includegraphics[width=0.9\textwidth]{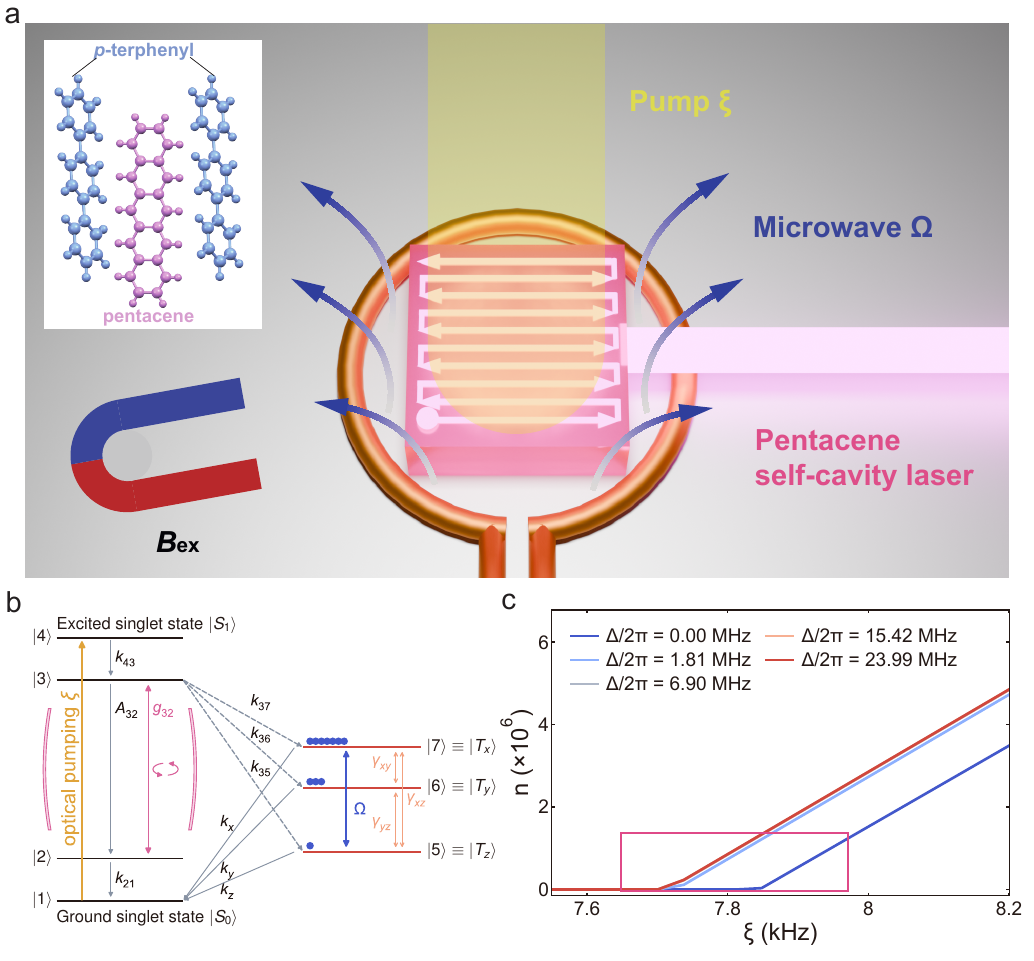}
  \caption{\textbf{Architecture and mechanism of monolithic LTM}. \textbf{a}, Opposite facets perpendicular to the clevage \textit{ab} plane of a Pc:Ptp single crystal form a self-cavity that sustains laser oscillations when the crystal is optically pumped at rate $\xi$ beyond the threshold. The lasing crystal is simultaneously irradiated by a microwave coil that drives the spin transitions in pentacene triplets at rate %driven on the $\lvert T_x\rangle\leftrightarrow\lvert T_z\rangle$ transition with angular Rabi frequency 
  $\Omega$. Applying static magnetic fields $B_{\mathrm{ex}}$ would detune the spin transition frequency from the drive causing the population redistribution of the pentacene triplet sublevels that would affect the self-cavity laser threshold and output. %and exposed to an external field $B_{\mathrm{ex}}$. 
  Inset: structures of pentacene and \textit{p}-terphenyl. \textbf{b}, %\cob{[Comment: 1. replace 'photoexcitation' to 'optical pumping'; 2. $S_1$ and $S_0$ should be the same as other level notations that have $|$ and $\rangle$; 3. $g_{32}$ is missing and it would be better to draw two mirrors surrounding the singlet transitions showing the singlet-cavity coupling. 4. replace all '$>$' to be '$\rangle$'; 5. '$d_{67, 56, 57}$' can be removed as they are dephasing processes not transitions.]}
  The seven-level model links the optical and microwave transitions among the pentacene singlets and triplets, where the relaxations within the vibrational states of the ground ($k_{21}$) and excited ($k_{43}$) singlets, optical spontaneous emission ($A_{32}$), intersystem crossing ($k_{35, 36, 37}$), spin-lattice relaxations among the triplet sublevels ($\gamma_{xy, yz, xz}$) and triplet depopulations ($k_{x,y,z}$) are considered. The strength of the coupling between singlets and cavity field is denoted by $g_{32}$.  %pumped lasing and with optical pumping, singlet relaxation, intersystem crossing, triplet relaxation and microwave coupling; Supplementary Table S1 lists the parameters. 
  \textbf{c}, Dependence of the laser threshold on the magnetic-field-induced detunings $\Delta$ between the $\lvert T_x\rangle\leftrightarrow\lvert T_z\rangle$ transition and microwave drive %Endpoint coherent-field photon number $n=|\langle\hat a(1~\mathrm{ms})\rangle|^2$ versus pump rate for five detunings 
%  at $\Omega/2\pi=0.1~\mathrm{MHz}$. \cob{[Comment: optimize the width of figure. 1c so that the right boundary aligns with figure. 1a]}%The marked threshold window spans the resonant and far-detuned pump thresholds.
  at $\Omega/2\pi=0.08~\mathrm{MHz}$. %\cob{[Comment: optimize the width of figure. 1c so that the right boundary aligns with figure. 1a]}%The marked threshold window spans the resonant and far-detuned pump thresholds.
  }
  \label{fig1:wide}
\end{figure*}

%The magnetic response of a Pc:Ptp laser depends on the connection between its triplet populations and optical gain. The Zeeman interaction shifts the $\lvert T_x\rangle\leftrightarrow\lvert T_z\rangle$ transition, changing the microwave-driven transfer between sublevels with unequal decay rates. The pump sets the distance from threshold, while the microwave Rabi frequency controls the breadth of the resonant response. Their combined effect determines whether the optical signal is best suited to detecting a large output change or resolving a small field increment.

Fig.~\ref{fig1:wide}(a) shows the architecture of monolithic LTM based on a Pc:Ptp single crystal. It has been experimentally demonstrated that the opposite facets perpendicular to the cleavage $ab$ plane of a sub-mm-thick crystal of Pc:Ptp can form a self-cavity\cite{zhangRoomTemperatureSelfCavityLasing2025} enabling the pentacene lasing under 590-nm optical pumping at rate $\xi$ above the threshold. In additional to the optical pumping, the crystal is also irradiated by a microwave coil resonantly driving the spin transition at rate $\Omega$ between the photoexcited metastable triplet sublevels $\lvert T_x\rangle$ and $\lvert T_z\rangle$ shown in Fig.~\ref{fig1:wide}(b). When an external static field $B_{\mathrm{ex}}$ is applied, the triplet transition is detuned from the fixed microwave drive, causing the population redistribution in the triplet sublevels. Due to the unequal depopulation rates of the sublevels, the magnetic-field-induced population redistribution changes the population restored to the ground singlets participating the lasing process, thus affecting the laser threshold and output.

The above LTM principle can be explicitly described with a seven-level model shown in Fig.~\ref{fig1:wide}(b). The optically pumped pentacene molecules have two dynamical pathways, either completing the singlet optical cycle via fluorescence/lasing or entering the non-degenerate triplet manifold through intersystem crossing. We simplify the singlet dynamics using a four-level configuration where $|1\rangle$ and $|2\rangle$ ($|3\rangle$ and $|4\rangle$) denote the vibrational states of the ground (excited) singlet state $|S_0\rangle$ ($|S_1\rangle$). The rates of the vibrational relaxations and spontaneous emission are $k_{21, 43}$ and $A_{32}$, respectively. The self-cavity mode facilitates the stimulated emission which is characterized by the optical coupling strength $g_{32}$. In terms of the triplet dynamics, the anisotropic intersystem crossing with rates $k_{35,36,37}$~\cite{sloop1981electron} and unequal triplet decays to $|S_0\rangle$ at rates $k_{x,y,z}~$\cite{wuUnravelingRoomTemperatureSpin2019} establish instantaneous nonequilibrium population distributions in the triplet sublevels, $\lvert T_x\rangle$, $\lvert T_y\rangle$ and $\lvert T_z\rangle$ with a ratio of 0.76:0.16:0.08~\cite{sloop1981electron}, which will be suppressed via the spin-lattice relaxations among the sublevels at rates $\gamma_{xy, yz, xz}$. The population imbalance can also be minimized by the microwave coupling between sublevels, such as $\lvert T_x\rangle$ and $\lvert T_z\rangle$, via the saturation effect~\cite{freed1967theory}, while the Zeeman shift of the spin transition would decouple the drive field, retrieving the overpopulated $\lvert T_x\rangle$. Due to the quickest depopulation of  $\lvert T_x\rangle$ to $|S_0\rangle$ among the sublevels (see the parameter table in \textbf{Supplementary Material}), the magnetic-field-induce detuning will lead to more population restored to the singlets for optical cycles, thus lowering the laser threshold or increasing the laser output under a constant optical pumping.

To verify the LTM principle, we numerically analyzed the self-cavity lasing dynamics of the seven-level system based on the rotating-frame Hamiltonian under the rotating-wave approximation (in units with $\hbar=1$)
\begin{equation}
  \hat{H} = \frac{\Delta}{2}\sum_{k=1}^N\left(\hat{\sigma}_{77}^{(k)}-\hat{\sigma}_{55}^{(k)}\right)
  + g_{32}\left(\hat{a}\sum_{k=1}^N\hat{\sigma}_{32}^{(k)}+ \hat{a}^{\dagger}\sum_{k=1}^N\hat{\sigma}_{23}^{(k)}\right)
  + \frac{\Omega}{2}\sum_{k=1}^N\left(\hat{\sigma}_{57}^{(k)}+\hat{\sigma}_{75}^{(k)}\right).
  \label{eq:hamiltonian}
\end{equation}
We model $N$ identical pentacene molecules coupled uniformly to one optical mode of the Pc:Ptp self-cavity. The mode is resonant with the $\lvert3\rangle\leftrightarrow\lvert2\rangle$ singlet transition and has annihilation and creation operators $\hat a$ and $\hat a^\dagger$. For molecule $k$, $\hat\sigma_{ij}^{(k)}=\lvert i\rangle^{(k)}\langle j\rvert^{(k)}$ maps the transition from level $j$ to level $i$ and $\hat\sigma_{ii}^{(k)}$ is the population of level  $i$. The triplet sublevels $\lvert5\rangle,\lvert6\rangle, \textrm{and }\lvert7\rangle$ correspond to $\lvert T_z\rangle,\lvert T_y\rangle, \textrm{and }\lvert T_x\rangle$ as shown in Fig.~\ref{fig1:wide}(b). $g_{32}$ is the single-molecule optical coupling strength and $\Omega$ is the angular Rabi frequency on the $\lvert7\rangle\leftrightarrow\lvert5\rangle$ ($\lvert T_x\rangle\leftrightarrow\lvert T_z\rangle$) transition. Since the microwave driving frequency $\omega_\textrm{mw}$ is fixed at the zero-field $\lvert T_x\rangle\leftrightarrow\lvert T_z\rangle$ transition, the external magnetic field controls the lasing dynamics through $\Delta=\lvert \omega_{57}-\omega_{\mathrm{mw}}\rvert$, where $\omega_{57}$ is magnetic-field dependent. Based on Eq.~\eqref{eq:hamiltonian} and the master-equation approach~\cite{gardiner2004handbook,wu2022superradiant} (see \textbf{Methods}), the time-dependent solution of the optical photon number $n=|\alpha|^2$ can be obtained in which the coherent cavity amplitude is defined by $\alpha=\langle\hat a\rangle$.

%We first evaluated the laser thresholds at a fixed $\Omega/2\pi=0.1~\mathrm{MHz}$ and various detunings $\Delta$ as shown in Fig.~\ref{fig1:wide}(c). The threshold curves clearly show a magnetic-field-controlled threshold window. By varying the detuning from the resonance condition ($\Delta/2\pi=0$) to $\Delta/2\pi\approx24$ MHz, the pump threshold is almost halved from 0.35 to around 0.2 MHz. This consolidates the LTM concept, and indicates that for the realistic implementation, with a fixed pump rate, large optical output variations from the crystal can be observed under the application of static magnetic fields. It is worth noting that the microwave drive is essential for LTM and other trials of $\Omega$, except $\Omega=0$, also enable the threshold shifts but with different magnitudes (see \textbf{Supplementary Material}).
We first evaluated the laser thresholds at a fixed $\Omega/2\pi=0.08~\mathrm{MHz}$ and various detunings $\Delta$ as shown in Fig.~\ref{fig1:wide}(c). The threshold curves clearly show a magnetic-field-controlled threshold window. By varying the detuning from the resonance condition ($\Delta/2\pi=0$) to $\Delta/2\pi\approx24$ MHz, the pump threshold is reduced. This consolidates the LTM concept, and indicates that for the realistic implementation, with a fixed pump rate, large optical output variations from the crystal can be observed under the application of static magnetic fields. It is worth noting that the microwave drive is essential for LTM and other trials of $\Omega$, except $\Omega=0$, also enable the threshold shifts but with different magnitudes (see \textbf{Supplementary Material}).

\subsection{Anisotropic Zeeman response of the spin transition}

\begin{figure*}[htbp!]
  \centering
  \includegraphics[width=\textwidth]{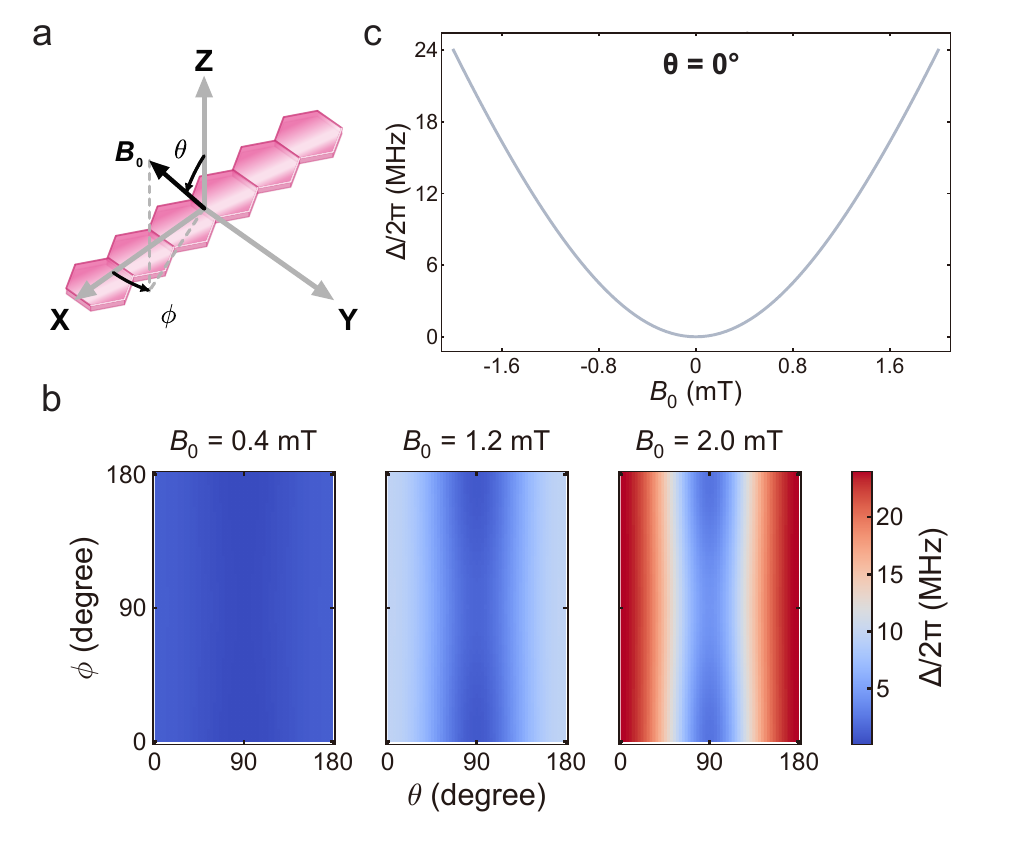}
  \caption{\textbf{Anisotropic Zeeman shifts of the $\lvert T_x\rangle\leftrightarrow\lvert T_z\rangle$ transition.} \textbf{a}, Field orientation relative to the pentacene principal axes: $X$ and $Y$ are the long and short molecular axes, $\theta$ is the polar angle from the out-of-plane molecular axis $Z$, and $\phi$  is the azimuth in the $XY$ plane. \textbf{b}, Angular detuning maps at $B_0=0.4$, $1.2$ and $2.0~\mathrm{mT}$.%Calculated detunings of the $\lvert T_x\rangle\leftrightarrow\lvert T_z\rangle$ transition from the zero-field condition/microwave driving frequency, versus the bias field $B_0$ at $\theta=0^{\circ}$. Negative values denote field reversal along $Z$.\cob{[Comment: please make sure the right boundaries of the figure 2b and 2c aligned.]}
  \textbf{c},Calculated detunings of the $\lvert T_x\rangle\leftrightarrow\lvert T_z\rangle$ transition from the zero-field condition/microwave driving frequency, versus the bias field $B_0$ at $\theta=0^{\circ}$. Negative values denote field reversal along $Z$. %Angular detuning maps at $B_0=0.4$, $1.2$ and $2.0~\mathrm{mT}$.\cob{[Comment: remove the second decimals of the $B_0$ values in figure 2c.]} %on a shared colour scale. The largest shift occurs for fields parallel or antiparallel to $Z$. Supplementary Figs. S2 and S3 resolve the azimuthal dependence at $\theta=0^{\circ}$ and $90^{\circ}$, respectively.
  }
  \label{fig2:wide}
\end{figure*}

As the LTM output is sensitive to the detuning, it is crucial to quantify the magnetic-field-dependence of the $\lvert T_x\rangle\leftrightarrow\lvert T_z\rangle$ transition frequency. Here, we consider a bias field $B_0$ with the orientation that is defined relative to the molecular principal axes in Fig.~\ref{fig2:wide}(a) where $\theta$ is a polar angle from the $Z$ axis and $\phi$ is the azimuthal angle from the $X$ axis within the $XY$ plane. According to the total pentacene triplet Hamiltonian considering the Zeeman effect and dipolar-interaction-induced zero-field splitting (ZFS)~\cite{hintze2017photoexcited}, the transition frequencies among the triplet sublevels can be calculated by diagonalizing the following Hamiltonian matrix under the basis of the states defined by the molecular principal axes~\cite{wuEnhancedQuantumSensing2022},
\begin{equation}
  \hat{H}_{\mathrm{tot}} =
\begin{pmatrix}
X & -\mathrm{i}\gamma_{\mathrm{e}} B_0 \cos\theta & \mathrm{i}\gamma_{\mathrm{e}} B_0 \sin\theta\sin\phi \\
\mathrm{i}\gamma_{\mathrm{e}} B_0 \cos\theta & Y & -\mathrm{i}\gamma_{\mathrm{e}} B_0 \sin\theta\cos\phi \\
-\mathrm{i}\gamma_{\mathrm{e}} B_0 \sin\theta\sin\phi & \mathrm{i}\gamma_{\mathrm{e}} B_0 \sin\theta\cos\phi & Z
\end{pmatrix},
  \label{eq:hamiltonian_tot_matrix}
\end{equation}
where $\gamma_{\mathrm e}$ is the electron gyromagnetic ratio and $B_0$ is the bias-field magnitude. The energies of the states
\begin{equation}
  \begin{aligned}
X &= \frac{1}{3}D - E, \\
Y &= \frac{1}{3}D + E, \\
Z &= -\frac{2}{3}D,
\end{aligned}
  \label{eq:ZFS}
\end{equation}
which are determined by the ZFS parameters of Pc:Ptp, $D=1395.57~\mathrm{MHz}$ and $E=-53.35~\mathrm{MHz}$~\cite{yang2000zerofield}. Therefore, the detuning $\Delta$ corresponds to the frequency shift from the zero-field $\lvert T_x\rangle\leftrightarrow\lvert T_z\rangle$ transition at $D-E\approx1.45$ GHz.

By varying $\theta$ and $\phi$, we mapped the angular dependence of $\Delta$ at three selected bias magnitudes, $B_0=0.4, 1.2$ and 2 mT, respectively, as shown in Fig.~\ref{fig2:wide}(b). The angular maps reveal that fields parallel or antiparallel to the molecular axis $Z$, i.e., $\theta=0^{\circ}$ or $180^{\circ}$ can produce the largest detuning. For instance, at $B_0=2$ mT, the bias field applied perpendicular to the molecular $XY$ plane induces a 24-MHz detuning which is about six-fold enhancement compared to that obtained when $B_0$ is applied within the $XY$ plane. Compared with $\theta$, $\phi$ shows much weaker effects on the detunings (more detailed plots can be found in \textbf{Supplementary Material}). We therefore align the bias/test field with $Z$ in the subsequent simulations for evident LTM response.

Despite the comparably large Zeeman response obtained at $\mathbf{B_0}$//$Z$, the detuning is approximately quadratic near zero field [Fig.~\ref{fig2:wide}(c)], reflecting the second-order Zeeman shift of nondegenerate zero-field states controlled by ZFS~\cite{hintze2017photoexcited}. The local field-to-frequency slope consequently vanishes at zero total field which is unfavorable for magnetometry. A reasonable choice of the bias-field magnitude is therefore critical for achieving the calibration-friendly linear response and establishing the most sensitive condition in the present fixed-drive readout scheme.

\subsection{Optimization of operating conditions}

\begin{figure*}[htbp!]
  \centering
  \includegraphics[width=\textwidth]{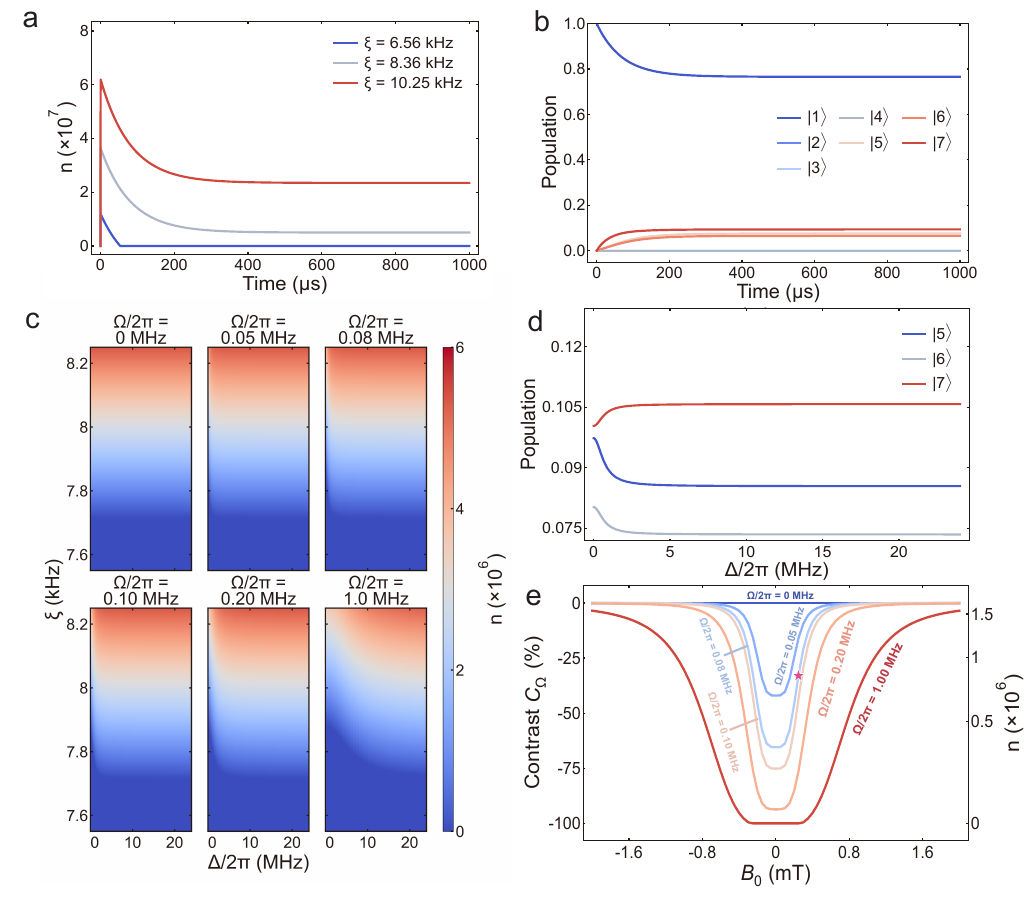}
  \caption{\textbf{Optimization of operating conditions for LTM. }%election of the bias field and microwave drive. 
  \textbf{a}, Without bias fields, the time evolution of the photon number obtained under different optical pump rates and a fixed microwave drive %$n=|\langle\hat a\rangle|^2$ for $\xi=0.150$, $0.475$ and $0.800~\mathrm{MHz}$ at $\Delta/2\pi=0$ and 
%  $\Omega/2\pi=0.1~\mathrm{MHz}$. \textbf{b}, Without microwave drives, the time evolution of the population in the seven-level system at $\xi=0.15~\mathrm{MHz}$ and $\Delta/2\pi\approx24~\mathrm{MHz}$. \textbf{c}, Two-dimensional (2D) maps showing dependence of the quasi-steady-state photon number on the magnetic-field-induced detunings and optical pump rates under different microwave driving rates. %Endpoint $n$ versus pump rate and detuning for six microwave drives. 
  $\Omega/2\pi=0.1~\mathrm{MHz}$. \textbf{b}, Without microwave drives, the time evolution of the population in the seven-level system at $\xi=6.56~\mathrm{kHz}$ and $\Delta/2\pi\approx24~\mathrm{MHz}$. \textbf{c}, Two-dimensional (2D) maps showing dependence of the quasi-steady-state photon number on the magnetic-field-induced detunings and optical pump rates under different microwave driving rates. %Endpoint $n$ versus pump rate and detuning for six microwave drives. 
%  \cob{[Comment: be consistent with the use of brackets for 2$\pi$ through the manuscript, e.g., $\Omega$ in figure 3c.]} \textbf{d}, Magnetic-field-dependent triplet populations averaged over the pump duration $0.95$--$1.00~\mathrm{ms}$ at $\xi=0.475~\mathrm{MHz}$ and $\Omega/2\pi=0.1~\mathrm{MHz}$. \textbf{e}, Optical readout contrast $C_{\Omega}$ obtained with $\xi=0.475~\mathrm{MHz}$ at different bias fields and microwave drives. The optimal operating conditions of %Signed difference-over-sum contrast $C_\Omega$, referenced to $\Omega=0$ at the same $B_0$ and $\xi=0.475~\mathrm{MHz}$. The star identifies the operating point selected from the largest sampled positive slope of $n(B_0)$: 
   \textbf{d}, Magnetic-field-dependent triplet populations averaged over the pump duration $0.95$--$1.00~\mathrm{ms}$ at $\xi=8.36~\mathrm{kHz}$ and $\Omega/2\pi=0.1~\mathrm{MHz}$. \textbf{e}, Optical readout contrast $C_{\Omega}$ obtained with $\xi=7.88~\mathrm{kHz}$ at different bias fields and microwave drives. The optimal operating conditions of %Signed difference-over-sum contrast $C_\Omega$, referenced to $\Omega=0$ at the same $B_0$ and $\xi=0.475~\mathrm{MHz}$. The star identifies the operating point selected from the largest sampled positive slope of $n(B_0)$: 
%  $B_0=0.275~\mathrm{mT}$ and $\Omega/2\pi=0.1~\mathrm{MHz}$ (red star) shows the highest responsivity.\cob{[Comment: since there are two types of contrast defined in the paper, the symbol $C_{\Omega}$ should be added in the y-axis label for distinguishing from $C_{B}$]. The photon number can be labelled at the right Y-axis.}}
$B_0=0.247~\mathrm{mT}$ and $\Omega/2\pi=0.08~\mathrm{MHz}$ (pink star) shows the highest responsivity.}
  \label{fig3:wide}
\end{figure*}

%To identify this operating point, we examine the combined influence of the optical pumping, microwave drive and bias on the self-cavity laser output. Towards continuous-wave (CW) LTM, we first select a reference pump rate that can maintain finite laser output over a quasi-CW pump duration of 1 ms with an optical coupling strength of $g_{32}=6.0\times10^{5}~\mathrm{rad\,s^{-1}}$. Weaker coupling requires a larger singlet inversion to balance cavity losses and suppresses late-time emission (see \textbf{Supplementary Material}). Under resonant microwave driving at $\Omega/2\pi=0.1~\mathrm{MHz}$, emission at $\xi=0.15~\mathrm{MHz}$ decays to zero by $1~\mathrm{ms}$ showing a transient behavior, whereas $\xi=0.475$ and $0.8~\mathrm{MHz}$ maintain finite CW output [Fig.~\ref{fig3:wide}(a)]. We thus use the modest $\xi=0.475~\mathrm{MHz}$ as the reference pump rate for the subsequent drive and bias comparison. The undriven population dynamics shown in Fig.~\ref{fig3:wide}(b) also confirms the quasi-CW state.
To identify this operating point, we examine the combined influence of the optical pumping, microwave drive and bias on the self-cavity laser output. Towards continuous-wave (CW) LTM, we first select a reference pump rate that can maintain finite laser output over a quasi-CW pump duration of 1 ms with an optical coupling strength of $g_{32}=6.0\times10^{5}~\mathrm{rad\,s^{-1}}$. Weaker coupling requires a larger singlet inversion to balance cavity losses and suppresses late-time emission (see \textbf{Supplementary Material}). Under resonant microwave driving at $\Omega/2\pi=0.1~\mathrm{MHz}$, emission at $\xi=6.56~\mathrm{kHz}$ decays to zero by $1~\mathrm{ms}$ showing a transient behavior, whereas $\xi=8.36$ and $10.25~\mathrm{kHz}$ maintain finite CW output [Fig.~\ref{fig3:wide}(a)]. We thus use the modest $\xi=8.36~\mathrm{kHz}$ as the reference pump rate for the subsequent population analysis, and $\xi=7.88~\mathrm{kHz}$, close to the resonant thresholds, for the drive and bias comparison. The undriven population dynamics shown in Fig.~\ref{fig3:wide}(b) also confirms the quasi-CW state.

%Fig.~\ref{fig3:wide}(c) reveals that microwave-driven triplet redistribution raises the lasing threshold and reduces above-threshold emission near resonance. At $\xi=0.475~\mathrm{MHz}$ and $\Omega/2\pi=0.1~\mathrm{MHz}$, resonant driving redistributes population towards $\lvert5\rangle$ ($\lvert T_z\rangle$), whose direct decay to the singlet ground state is slowest~\cite{wuUnravelingRoomTemperatureSpin2019}. The late-time total triplet occupation consequently increases from around $90\%$ at $\Delta/2\pi\approx24~\mathrm{MHz}$ to $94.4\%$ at resonance [Fig.~\ref{fig3:wide}(d)]. The increased triplet occupation restricts singlet optical cycling and raises the lasing threshold.
Fig.~\ref{fig3:wide}(c) reveals that microwave-driven triplet redistribution raises the lasing threshold and reduces above-threshold emission near resonance. At $\xi=8.36~\mathrm{kHz}$ and $\Omega/2\pi=0.1~\mathrm{MHz}$, resonant driving redistributes population towards $\lvert5\rangle$ ($\lvert T_z\rangle$), whose direct decay to the singlet ground state is slowest~\cite{wuUnravelingRoomTemperatureSpin2019}. The late-time total triplet occupation consequently increases from around 26.5\% at $\Delta/2\pi\approx24~\mathrm{MHz}$ to 27.8\% at resonance [Fig.~\ref{fig3:wide}(d)]. The increased triplet occupation restricts singlet optical cycling and raises the lasing threshold.

To optimize the microwave drives, we quantify the reduction in laser output relative to the undriven case using the contrast
\begin{equation}
C_{\Omega}(B_0)=\frac{n(B_0,\Omega)-n(B_0,0)}{n(B_0,\Omega)+n(B_0,0)},
\label{eq:contrastdrive}
\end{equation}
%where the driven and undriven outputs are evaluated at the same bias field and pump rate at $1~\mathrm{ms}$. At the fixed pump rate $\xi=0.475~\mathrm{MHz}$ and $B_0=0$, $C_{\Omega}$ changes from $-35\%$ to $-79\%$ as $\Omega/2\pi$ increases from $0.05$ to $2~\mathrm{MHz}$ [Fig.~\ref{fig3:wide}(e)]. Increasing the microwave drive deepens but also broadens the field-dependent optical contrast dip, so a larger contrast magnitude does not necessarily provide a steeper field response.
where the driven and undriven outputs are evaluated at the same bias field and pump rate at $1~\mathrm{ms}$. At the fixed pump rate $\xi=7.88~\mathrm{kHz}$ and $B_0=0$, $C_{\Omega}$ changes from -42\% to -100\% as $\Omega/2\pi$ increases from $0.05$ to $1~\mathrm{MHz}$. [Fig.~\ref{fig3:wide}(e)]. Increasing the microwave drive deepens but also broadens the field-dependent optical contrast dip, so a larger contrast magnitude does not necessarily provide a steeper field response.

%We therefore select the optimized microwave drive and bias using the photon-number responsivity $\mathrm{d}n/\mathrm{d}B_0$, estimated from neighbouring bias fields. Due to the symmetrical response for the different polarities of the bias fields shown in Fig.~\ref{fig3:wide}(e), we only need to evaluate the responsivity for the positive bias field. At $\xi=0.475~\mathrm{MHz}$, the largest responsivity is $2.91\times10^{8}~\mathrm{mT}^{-1}$, for $\Omega/2\pi=0.1~\mathrm{MHz}$ on the interval centered at $B_0=0.275~\mathrm{mT}$. Around this bias field, small changes in the applied field produce approximately linear changes in the optical output. We retain this bias and microwave drive for the subsequent pump-dependent sensitivity analysis. \cob{[Comment: the detailed discussion about the SI figures should be moved to SI. In main text, SI appears only to support the claim made based on the figures/results in the main text.]}
We therefore select the optimized microwave drive and bias using the photon-number responsivity $\mathrm{d}n/\mathrm{d}B_0$, estimated from neighbouring bias fields. Due to the symmetrical response for the different polarities of the bias fields shown in Fig.~\ref{fig3:wide}(e), we only need to evaluate the responsivity for the positive bias field. At $\xi=7.88~\mathrm{kHz}$, the largest responsivity is $4.95\times10^{6}~\mathrm{mT}^{-1}$, for $\Omega/2\pi=0.08~\mathrm{MHz}$ at $B_0=0.247~\mathrm{mT}$. Around this bias field, small changes in the applied field produce approximately linear changes in the optical output. We retain this bias and microwave drive for the subsequent pump-dependent sensitivity analysis.

\subsection{LTM performance}

\begin{figure*}[htbp!]
  \centering
  \includegraphics[width=1.0\textwidth,height=\textheight,keepaspectratio]{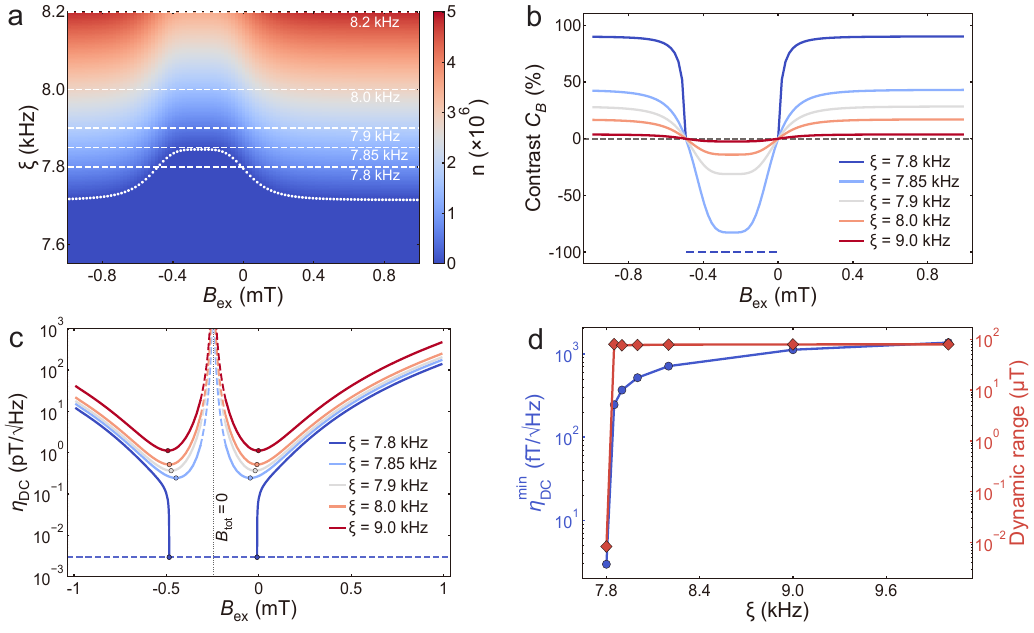}
  \caption{\textbf{LTM performance under the optimal bias field and microwave drive %\cogr{$B_0=0.247~\mathrm{mT}$ and $\Omega/2\pi=0.08~\mathrm{MHz}$}
  }. %\textbf{a}, Endpoint coherent-field photon-number proxy $n=|\langle\hat a(1~\mathrm{ms})\rangle|^2$ versus external field for five microwave drives at $\xi=0.475~\mathrm{MHz}$.
  %\cob{[Comment: figure 4a can be removed since it is almost the same as figure 3e]} %\textbf{b}, Threshold curves obtained at different external test fields. 
  %\cob{[Comment: figure 4b can be removed since it is almost the same as figure 1c]} %Panels \textbf{b}--\textbf{h} use $\Omega/2\pi=0.1~\mathrm{MHz}$. 
  \textbf{a}, A 2D-map showing the dependence of the quasi-steady-state photon number $n$ obtained with the 1-ms optical pumping on the pump rate and external test field. White dots: lasing thresholds at each test field $B_\textrm{ex}$. %Endpoint $n$ versus $B_{\mathrm{ex}}$ and $\xi$; horizontal dashed guides mark $\xi=0.350$, $0.400$, $0.600$ and $0.800~\mathrm{MHz}$. 
  %\cob{[Comment: Since figure 4a and 4b can be removed, this figure 4c can be used as a new figure 4a and relabel the other subfigures. check the plot and replot the figure avoiding the grids. The meanings of the two vertical dashed lines should be clarified or removed.]}
  \textbf{b}, Dependence of the optical readout contrast $C_B$ referenced on the pump rate. Dashed lines indicate $n=0$ %mark $n(B_{\mathrm{ex}})=0$
  at $\xi=7.8~\mathrm{kHz}$. %\cob{[Better to label $C_B$ in the axis title to distinguish from $C_\Omega$]} 
  \textbf{c}, Dependence of the %photon-shot-noise-limited
  LTM sensitivity on the test field and pump rate. The markers identify the symmetric sensitivity minima, i.e., the optimal sensitivities $\eta_{\mathrm{DC}}^\textrm{min}$ with respect to the compensation field at different optical pump rates. Dash lines indicate unavailable sensitivities of LTM near the compensation field.%\cogr{The blue horizontal dashed line locates the minima obtained with $\xi=7.8~\mathrm{kHz}$; the part of this curve between its two minima, where $n=0$ over most of the interval, is not shown.} %The coarse-grid curves incorporate the local finite-step estimates in panel~\textbf{f} near compensation. 
  %\textbf{d}, Magnified plots of the sensitivity trends near the compensation field corresponding to the near-zero total-field conditions where the vertical line indicates $B_{\mathrm{tot}}=0$. %\cogr{No curve is shown for $\xi=7.8~\mathrm{kHz}$, for which $n=0$ in this field window.} 
  %Local sensitivity estimate $\eta_h$ over $|B_{\mathrm{tot}}|\leq49.5~\mu\mathrm{T}$, using outward one-sided differences with $h=2.75~\mu\mathrm{T}$. The negative-total-field branch is extended by field-reversal symmetry. The vertical guide marks $B_{\mathrm{tot}}=0$, or $B_{\mathrm{ex}}=-0.275~\mathrm{mT}$. 
%  \textbf{g}, The optimal LTM sensitivities with their associated dynamic ranges obtained with different pump rates. %Minimum sensitivity (left) and full width of the interval containing $B_{\mathrm{ex}}=0$ with $|\mathrm{d}\eta/\mathrm{d}B_{\mathrm{ex}}|\leq10^{-3}~\mathrm{nT}/(\sqrt{\mathrm{Hz}}\,\mathrm{mT})$ (right). 
%  \textbf{e}, The optimal LTM sensitivities with their associated dynamic ranges obtained with different pump rates. %Minimum sensitivity (left) and full width of the interval containing $B_{\mathrm{ex}}=0$ with $|\mathrm{d}\eta/\mathrm{d}B_{\mathrm{ex}}|\leq10^{-3}~\mathrm{nT}/(\sqrt{\mathrm{Hz}}\,\mathrm{mT})$ (right). 
  \textbf{d}, The optimal LTM sensitivities with their associated high-sensitivity dynamic ranges obtained with different pump rates. %\cogr{The right axis gives the full width of the connected interval containing each sensitivity minimum in which $|\eta/\eta_{\min}-1|<0.10$.}
%  \textbf{h}, Dependence of the LTM sensitivity and dynamics range on the pump rate at the zero-total-field condition. %Finite-step $\eta_h(0)$ at zero total field (left) and the one-sided interval width over which $|\eta_h(B_{\mathrm{tot}})/\eta_h(0)-1|\leq1\%$ (right, in nT). Panel~\textbf{h} is step-dependent; its reference field and range criterion differ from those in panel~\textbf{g}. Numerical definitions are given in Methods.
%  \textbf{f}, Dependence of the LTM sensitivity and dynamic range on the pump rate at the zero-total-field condition. Both quantities are unavailable at $\xi=7.8~\mathrm{kHz}$ since $n=0$. %Finite-step $\eta_h(0)$ at zero total field (left) and the one-sided interval width over which $|\eta_h(B_{\mathrm{tot}})/\eta_h(0)-1|\leq1\%$ (right, in nT). Panel~\textbf{h} is step-dependent; its reference field and range criterion differ from those in panel~\textbf{g}. Numerical definitions are given in Methods.
  %\textbf{f}, Dependence of the LTM sensitivity and dynamic range on the pump rate at the zero-total-field condition. Both quantities are unavailable at $\xi=7.8~\mathrm{kHz}$ since $n=0$. \cogr{The right axis gives the one-sided width on $B_{\mathrm{tot}}\geq0$ satisfying $|\eta_h(B_{\mathrm{tot}})/\eta_h(0)-1|<0.10$, with fixed $h=2.75~\mu\mathrm{T}$.}
  }
  \label{fig4:wide}
\end{figure*}

Using the optimal bias field $B_0=0.247~\mathrm{mT}$ and microwave drive $\Omega/2\pi=0.08~\mathrm{MHz}$ determined above, we evaluate the LTM performance at different optical pump rates corresponding to the near- and above-threshold conditions. Here, we define a total magnetic field $B_{\mathrm{tot}}=B_0+B_{\mathrm{ex}}$ which considers the external test field $B_{\mathrm{ex}}$ is collinear with the bias field, thereby resembling the trend of the Zeeman effect caused by $B_0$ on the spin transition (see \textbf{Supplementary Material}). By varying the optical pump rates and test fields, Fig.~\ref{fig4:wide}(a) reveals the overall output minimum at the compensation field $B_{\mathrm{ex}}=-B_0=$$-0.247$ mT, corresponding to the zero total field, for the selected range of the optical pump rates from 7.55 to 8.2~kHz. It is consistent with the zero-detuning conditions shown in Fig.~\ref{fig3:wide}(c) indicating the resonant population transfer to the long-lived $\lvert T_z\rangle$. Increasing the pump rate raises the optical output without shifting the compensation field (see \textbf{Supplementary Material}), thus the test fields symmetrical with respect to the compensation field give rise to the same behaviors in terms of lasing thresholds and sensitivities. As the test field shifts away from the compensation field, the threshold is reduced %\cogr{from 7.84~kHz near the compensation field to 7.71~kHz at $B_{\mathrm{ex}}=0.99$~mT (white dots)} 
due to mitigation of the triplet bottleneck in $\lvert T_z\rangle$ by detuning the spin transition from the microwave drive.

We then quantify the test-field-induced output change relative to the bias-field reference using the contrast
\begin{equation}
C_B(B_{\mathrm{ex}})=\frac{n(B_{\mathrm{ex}})-n(0)}{n(B_{\mathrm{ex}})+n(0)}.
\label{eq:contrast}
\end{equation}
%Here the photon numbers $n(B_{\mathrm{ex}})$ and $n(0)$ are obtained with same 1-ms optical pumping and evaluated at the test and bias fields, respectively. Since the field-dependent LTM response is symmetrical with respect to the compensation field $B_{\mathrm{ex}}=-0.275$ mT, the contrast is not only nulled at $B_\textrm{ex}=0$ but also at $B_\textrm{ex}=-0.45$ mT [Fig.~\ref{fig4:wide}(b)]. The signed contrast is obtained due to the bias field chosen at the middle of the monotonic response of the photon number with respect to the fields shown in Fig.~\ref{fig3:wide}(e). We found that near the compensation field, the largest LTM readout contrast above $-95\%$ is obtained at $\xi=0.35~\mathrm{MHz}$, which is exactly the pump threshold of the Pc:Ptp self-cavity laser operating at zero field shown in Fig.~\ref{fig1:wide}(c). It also implies the advantage of the near-threshold pumping in terms of the contrast over other pump rates\cob{[Comment: this needs to be proved by plotting adding the results for $\xi$ lower than 0.35 MHz in figure 4b to 4f.]}, especially, the above-threshold pumping would lower the contrast with increasing the pump rates.
Here the photon numbers $n(B_{\mathrm{ex}})$ and $n(0)$ are obtained at the test and bias fields, respectively, under the 1-ms optical pumping. As shown in Fig.~\ref{fig4:wide}(b), the signed contrast is obtained due to the bias field chosen at the middle of the monotonic response of the photon number with respect to the fields shown in Fig.~\ref{fig3:wide}(e). %Since the field-dependent LTM response is symmetrical, the contrast is not only nulled at $B_\textrm{ex}=0$ but also at $B_\textrm{ex}\approx-0.49$ mT.
As the optical pump rate  $\xi=$$7.8~\mathrm{kHz}$ corresponds to all possible (below-, near- and above-) threshold conditions for different $B_\textrm{ex}$ shown in Fig.~\ref{fig4:wide}(a), it can give rise to drastic contrast changes. Especially, when $B_\textrm{ex}$ is antiparallel to the bias field, the zero contrast at $B_\textrm{ex}=0$ abruptly becomes -100\%, and the contrast of unity is kept until $B_\textrm{ex}$ approaches -0.49 mT, due to the negligible photon numbers within this field range. Outside the range, $\xi=$$7.8~\mathrm{kHz}$  can also lead to positive contrasts with a maximum $C_\textrm{B}$ of $\sim$90\%. Those findings indicate the unique feature of LTM that such near-threshold pump rate provides the highest achievable contrast and steepest contrast changes at the critical fields $B_\textrm{ex}=0$ and $B_\textrm{ex}\approx-0.49$ mT compared to the above-threshold pumping. Because of the symmetry, only the LTM performance near $B_\textrm{ex}=0$ is evaluated hereinafter. %near the compensation field, the largest LTM readout contrast \cogr{of $-100\%$, where the laser output vanishes,} is obtained at $\xi=$\cogr{$7.8~\mathrm{kHz}$}, which \cogr{lies within the threshold window} of the Pc:Ptp self-cavity laser shown in Fig.~\ref{fig1:wide}(c). It also implies the advantage of the near-threshold pumping in terms of the contrast over other pump rates%\cob{[Comment: this needs to be proved by plotting adding the results for $\xi$ lower than 0.35 MHz in figure 4b to 4f.]}
%, especially, the above-threshold pumping would lower the contrast with increasing the pump rates.

%We further evaluate of the LTM performance in terms of the photon-shot-noise-limited sensitivity as shown in  Fig.~\ref{fig4:wide}(c). 
For DC magnetic-field detection, the photon-shot-noise-limited sensitivity can be projected based on~\cite{jeskeLaserThresholdMagnetometry2016}
\begin{equation}
\eta_{\mathrm{DC}}(B_{\mathrm{ex}})
=\left|\frac{\mathrm{d}B_{\mathrm{ex}}}{\mathrm{d}n}\right|\sqrt{\frac{n}{\kappa}},
%=\frac{\sqrt{n/\kappa}}{\left|\mathrm{d}n/\mathrm{d}B_{\mathrm{ex}}\right|}.
\label{eq:sensitivity}
\end{equation}
%where $\kappa/2\pi=1$  is the cavity photon-loss rate. At fixed $\kappa$, pumping improves the sensitivity when the field-dependent slope grows faster than $\sqrt n$. The calculated minima occur in pairs symmetric about compensation [Fig.~\ref{fig4:wide}(d)]. The lowest sampled value is $12.12~\mathrm{fT}/\sqrt{\mathrm{Hz}}$ at $\xi=5.000~\mathrm{MHz}$ and $B_{\mathrm{ex}}=-0.528$ or $-0.022~\mathrm{mT}$, corresponding to $B_{\mathrm{tot}}=\pm0.253~\mathrm{mT}$. The sensitivity is conditional on the stated photon-noise assumptions; the first-order model supplies the coherent field but does not determine its photon statistics.
where $\kappa=2.94\times10^{11}~\mathrm{rad\,s^{-1}}$ is the cavity photon-loss rate. At fixed $\kappa$, pumping improves the sensitivity when the field-dependent slope $|\mathrm{d}n/\mathrm{d}B_{\mathrm{ex}}|$ grows faster than $\sqrt n$. %The calculated minima occur in pairs symmetric about compensation
As shown in Fig.~\ref{fig4:wide}(c), the LTM's DC sensitivity $\eta_{\mathrm{DC}}$ varies with the test field. Near the compensation field $B_\textrm{ex}=-0.247$ mT, the quadratic response of the triplet's Zeeman shift discussed before results in almost invariant photon numbers, therefore the sensitivity at this specific region is unattainable. The %lowest \cogr{calculated} value
optimal sensitivity  $\eta_{\mathrm{DC}}^\textrm{min}=2.97~\textrm{fT}/\sqrt{\textrm{Hz}}$ is achieved with the near-threshold pumping at $\xi=$7.8$~\textrm{kHz}$ near $B_\textrm{ex}=0$. Notably, even slightly increasing the pump rate to 7.85 kHz would significantly degrade the sensitivity by about two orders of magnitude to %and $B_{\mathrm{ex}}=-0.485$ or $-0.009~\mathrm{mT}$, corresponding to $B_{\mathrm{tot}}=\pm0.238~\mathrm{mT}$. This minimum is a 1-ms transient: at this field, $n$ falls from 19 at $1~\mathrm{ms}$ to $4\times10^{-187}$ at $2~\mathrm{ms}$. For the other pump rates, $n$ at the minima changes by less than $0.06\%$ between 1 and $5~\mathrm{ms}$, and the lowest value is 
%$245.2~\textrm{fT}/\sqrt{\textrm{Hz}}$, revealing the criticality of LTM. Further enhancing the pumping would lead the optimal sensitivity to reach a plateau $\sim1~\textrm{pT}/\sqrt{\textrm{Hz}}$. It is also found that for different pump rates, the test field giving rise to the optimal sensitivity changes slightly due to \cob{[XXXX. Comment: the reason lead to the shift of the sensitivity minima in Fig.~\ref{fig4:wide}c requires explanations.]} Additionally, the high-sensitivity dynamic range has also been evaluated near $B_\textrm{ex}=0$. Here, the dynamic range is defined as the test-field range in which $\eta_{\mathrm{DC}}^\textrm{min}$ varies by 10\%\cite{nardelli2020conformal,li2025static}.  %at $\xi=7.85~\mathrm{kHz}$ and $B_{\mathrm{ex}}=-0.448$ or $-0.046~\mathrm{mT}$. The sensitivity is conditional on the stated photon-noise assumptions; the first-order model supplies the coherent field but does not determine its photon statistics.
245.2$~\textrm{fT}/\sqrt{\textrm{Hz}}$, revealing the criticality of LTM. Further enhancing the pumping would lead the optimal sensitivity to reach a plateau $\sim$1$~\textrm{pT}/\sqrt{\textrm{Hz}}$. It is also found that for different pump rates, the test field giving rise to the optimal sensitivity changes slightly due to the turning points of contrast minima approaching zero with stronger above-threshold pumping as shown in Fig.~\ref{fig4:wide}(b) (details in \textbf{Supplementary Material}). On the other hand, the high-sensitivity dynamic range has also been evaluated near $B_\textrm{ex}=0$. Here, the dynamic range is defined as the test-field range in which $\eta_{\textrm{DC}}^\textrm{min}$ varies by 10\%\cite{nardelli2020conformal,li2025static}. Fig.~\ref{fig4:wide}(d) clearly implies the trade-off between the high sensitivity and large dynamic range for quantum magnetometers\cite{schall2026laserenhanced} that the high-sensitivity dynamic range obtained with the near-threshold pumping of 10 nT is nearly four orders of magnitude narrower compared to that of around 80$~\mu$T achieved with the above-threshold pumping.  %\cogr{Additionally, the high-sensitivity dynamic range is evaluated around the field giving the minimum sensitivity for each pump rate. It is the full width of the connected test-field interval satisfying $|\eta_{\mathrm{DC}}(B_{\mathrm{ex}})/\eta_{\mathrm{DC}}^{\min}-1|<0.10$}\cite{nardelli2020conformal,li2025static}.  %at $\xi=7.85~\mathrm{kHz}$ and $B_{\mathrm{ex}}=-0.448$ or $-0.046~\mathrm{mT}$. The sensitivity is conditional on the stated photon-noise assumptions; the first-order model supplies the coherent field but does not determine its photon statistics.

\section{Discussion}\label{sec:discussion}

%The proposed Pc:Ptp magnetometer combines molecular-spin control and laser readout within a single self-cavity structure. Zeeman detuning changes microwave-driven transfer between $\lvert T_x\rangle$ and $\lvert T_z\rangle$, redistributing population among triplet sublevels with unequal decay rates. This redistribution changes the population available to the singlet optical cycle and shifts the laser threshold. Near threshold, the output is strongly suppressed around field compensation, producing a large contrast relative to the biased reference. Farther above threshold, pumping sustains more photons and a stronger differential response on the resonance flanks, where the calculated shot-noise limit reaches $12.12~\mathrm{fT}/\sqrt{\mathrm{Hz}}$. The locally flat, high-contrast region and the steep, sensitive flanks are complementary features of the same response. Pumping selects the useful feature without replacing the sensing medium or changing the optical-feedback architecture.
%\cob{[Including 1. enrich the family of criticality-enhanced quantum sensing\cite{Alushi2025Collective,DiCandia2023Critical,Mihailescu2026Critical}]; 2. Comparison with the sensitivity and dynamic range of the state-of-the-art.}

In this work, we theoretically demonstrate that combining pentacene's polarized triplets with the intrinsic self-cavity lasing of a Pc:Ptp single crystal enables organic solid-state LTM with a monolithic architecture. For achieving the optimal LTM performance, it is essential to optimize the bias field, optical pump rate and microwave driving collectively. At the lasing threshold, the phase transition sharpens the LTM's response, driving the readout contrast toward unity and unlocking an optimal biased DC sensitivity of 2.97 $\textrm{fT}/\sqrt{\textrm{Hz}}$. Our scheme thus enriches the paradigm of criticality-enhanced quantum sensing~\cite{Alushi2025Collective,DiCandia2023Critical,Mihailescu2026Critical}. Enhancing the optical pump slightly above threshold trades peak responsivity for applicability, which expands the high-sensitivity dynamic range by nearly four orders of magnitude to approximately 80 $\mu\textrm{T}$, while retaining sub-picotesla sensitivity of $\sim$ 0.25 $\textrm{pT}/\sqrt{\textrm{Hz}}$.

Benchmarked against state-of-the-art solid-state quantum magnetometers, this monolithic LTM achieves a compelling balance between sensitivity and simplicity. Within organic spin platforms, the optimal sensitivity of 2.97 $\textrm{fT}/\sqrt{\textrm{Hz}}$ obtained here shows four to nearly nine orders of magnitude improvement compared to the room-temperature Pc:Ptp DC magnetometry exploiting the maser-enhanced readout~\cite{wuEnhancedQuantumSensing2022} and fluorescence readout~\cite{singhRoomtemperatureQuantumSensing2025}. Among NV-ensemble-based DC magnetometers, conventional fluorescence readout achieves sub-picotesla sensitivities~\cite{barrySensitivityOptimization2020,wolfSubpicoteslaDiamond2015,xie2021hybrid} and the seminal proposal of NV LTM projects comparable femtotesla sensitivity~\cite{jeskeLaserThresholdMagnetometry2016}. Towards experimental implementations, NV-based LTM so far has relied on external-cavity absorption~\cite{dumeigeInfraredLaserThreshold2019,webbLaserThresholdMagnetometry2021}, seeded stimulated emission~\cite{hahlMagneticfielddependentStimulatedEmission2022}, or dual-media NV--semiconductor lasers~\cite{lindnerDualmediaLaserSystem2024,schall2026laserenhanced}, among which the optimal performance of a sub-picotesla sensitivity ($<$400 fT/$\sqrt{\textrm{Hz}}$) and an intrinsic dynamic range of $\pm$40 $\mu$T has recently been achieved~\cite{schall2026laserenhanced}. By contrast, with a pumping rate slightly above the threshold of the Pc:Ptp self-cavity laser, the comparable LTM performance can be realized without external cavities or auxiliary gain media. To experimentally realize the proposed LTM with the optimal performance, the next step would be the device engineering for suppressing pump-intensity fluctuations with a stable high-power pump source~\cite{jeskeLaserThresholdMagnetometry2016,sathian2017solid} and removing thermal loading on the organic crystals with efficient optical-coupling and cooling schemes~\cite{wu2020invasive,kemp2005thermal}. Beyond Pc:Ptp, owing to the variety of molecular spins, the host--guest crystal engineering~\cite{bogatko2016molecular,ng2023move,huang2026host,baylissEnhancingSpinCoherence2022} would offer an alternative route towards practical molecular-spin-based LTM. The chemical tunability of spin dynamics and optical gain lays the foundation of molecular spins for compact high-performance LTM at ambient conditions.

\section{Methods}\label{sec:methods}

\noindent\textbf{Lindblad master equation}

%We model $N$ identical pentacene molecules coupled uniformly to one optical mode of the Pc:Ptp self-cavity. The mode is resonant with the $\lvert3\rangle\leftrightarrow\lvert2\rangle$ singlet transition and has annihilation and creation operators $\hat a$ and $\hat a^\dagger$. For molecule $k$, $\hat\sigma_{ij}^{(k)}=\lvert i\rangle_k\langle j\rvert$ maps level $j$ to level $i$. The triplet levels $(5,6,7)$ correspond to $(T_z,T_y,T_x)$ [Fig.~\ref{fig1:wide}(b)]. In Eq.~\eqref{eq:hamiltonian}, $g_{32}$ is the single-molecule optical coupling and $\Omega$ is the angular Rabi frequency on the $\lvert5\rangle\leftrightarrow\lvert7\rangle$ transition.

In the rotating frame, the reduced density operator $\hat\rho$ obeys a Lindblad master equation~\cite{wuTheoreticalStudySuperradiant2024} with independent Markovian reservoirs, incoherent optical pumping and negligible thermal occupation of the optical mode. With $\hbar=1$,
\begin{equation}
\begin{aligned}
\dot{\hat\rho}={}&-\mathrm{i}[\hat H,\hat\rho]
  +\kappa\mathcal D[\hat a]\hat\rho\\
 &+\sum_{k=1}^{N}\Bigl(
 \xi\mathcal D[\hat\sigma_{41}^{(k)}]
 + k_{43}\mathcal D[\hat\sigma_{34}^{(k)}]
 + A_{32}\mathcal D[\hat\sigma_{23}^{(k)}]
 + k_{21}\mathcal D[\hat\sigma_{12}^{(k)}]
 \Bigr)\hat\rho\\
 &+\sum_{k=1}^{N}\sum_{i\in\mathcal T}\Bigl(
 k_{3i}\mathcal D[\hat\sigma_{i3}^{(k)}]
 + k_{i1}\mathcal D[\hat\sigma_{1i}^{(k)}]
 \Bigr)\hat\rho\\
 &+\sum_{k=1}^{N}\sum_{\substack{i,j\in\mathcal T\\i\ne j}}
 \gamma_{ij}\mathcal D[\hat\sigma_{ji}^{(k)}]\hat\rho
 +\sum_{k=1}^{N}\sum_{\substack{i,j\in\mathcal T\\i<j}}
 \frac{d_{\mathrm{e},ij}}{2}
 \mathcal D[\hat\sigma_{ii}^{(k)}-\hat\sigma_{jj}^{(k)}]\hat\rho ,
\end{aligned}
\label{eq:density}
\end{equation}
where $\mathcal T=\{5,6,7\}$ and the Lindblad superoperator $\mathcal D[\hat L]\hat\rho=\hat L\hat\rho\hat L^\dagger-\tfrac12\{\hat L^\dagger\hat L,\hat\rho\}$ for any operator $\hat L$. The singlet channels involves the dissipation processes of optical pumping ($\xi$), vibrational relaxation ($k_{43}$ and $k_{21}$) and spontaneous emission ($A_{32}$). The rates $k_{ij}$ and $\gamma_{ij}$ are indexed from initial to final level. For $i\in\mathcal T$, $k_{3i}$ denotes intersystem crossing and $k_{i1}$ denotes return to the ground singlet, with $(k_{51},k_{61},k_{71})=(k_z,k_y,k_x)$. The $\gamma_{ij}$ terms describe spin--lattice relaxation (e.g. $\gamma_{56}=\gamma_{zy}$), and $d_{\mathrm{e},ij}$ corresponds to the rate of spin dephasing. The test field enters Eq.~\eqref{eq:hamiltonian} through $\Delta=|\omega_{57}(B_{\mathrm{tot}})-\omega_{57}(0)|$, with $B_{\mathrm{tot}}=B_0+B_{\mathrm{ex}}$ for collinear fields along $Z$. We obtain $\omega_{57}(B_{\mathrm{tot}})$ from Eq.~\eqref{eq:hamiltonian_tot_matrix}, using angular frequencies throughout, and tune the microwave drive to $\omega_{57}(0)$. %The coherent output is even in the signed detuning for the initial conditions used here. We use $g_{32}=6.0\times10^5~\mathrm{rad\,s}^{-1}$ unless varied. The photon-loss rate is $\kappa=2\pi c/(\lambda Q)\simeq2.94\times10^{11}~\mathrm{s}^{-1}$ for $\lambda=645~\mathrm{nm}$ and $Q=9.92\times10^3$.

\noindent\textbf{First-order mean-field equations}

We take expectation values of the operators in Eq.~\eqref{eq:density} and close the equations by neglecting correlations so that $\langle\hat a\hat\sigma_{ij}^{(k)}\rangle\simeq\alpha s_{ij}$, where $\alpha=\langle\hat a\rangle$ and $s_{ij}=\langle\hat\sigma_{ij}^{(k)}\rangle$. The coherence $s_{ij}$ is common to all molecules, $s_{ji}=s_{ij}^*$ and $p_i=s_{ii}$ is the population of level $i$. The cavity amplitude and optical coherence obey
\begin{subequations}\label{eq:first-order-cavity}
\begin{align}
\dot\alpha&=-\tfrac{\kappa}{2}\alpha-\mathrm{i}Ng_{32}s_{23},\\
\dot s_{23}&=-\Gamma_{32}s_{23}+\mathrm{i}g_{32}\alpha(p_3-p_2),
\end{align}
\end{subequations}
with $\Gamma_{32}=\tfrac12(A_{32}+k_{21}+k_{35}+k_{36}+k_{37})$. The singlet populations obey
\begin{subequations}\label{eq:first-order-singlet}
\begin{align}
\dot p_2&=A_{32}p_3-k_{21}p_2+R_{\mathrm{cav}},\\
\dot p_3&=k_{43}p_4-(A_{32}+k_{35}+k_{36}+k_{37})p_3-R_{\mathrm{cav}},\\
\dot p_4&=\xi p_1-k_{43}p_4.
\end{align}
\end{subequations}
where $R_{\mathrm{cav}}=2g_{32}\operatorname{Im}(\alpha^*s_{23})$ is the net cavity-induced transfer from level $\lvert3\rangle$ to level $\lvert2\rangle$ and $p_1=1-\sum_{i=2}^7p_i$.

The microwave-driven coherence evolves as
\begin{equation}
\dot s_{57}=-(\Gamma_{57}+\mathrm{i}\Delta)s_{57}
 +\tfrac{\mathrm{i}\Omega}{2}(p_7-p_5),
\label{eq:first-order-triplet-coherence}
\end{equation}
with decay rate
\begin{equation}
\Gamma_{57}=\tfrac12(k_z+k_x+\gamma_{zy}+\gamma_{zx}+\gamma_{xy}+\gamma_{xz})
 +d_{\mathrm{e},57}+\tfrac14(d_{\mathrm{e},56}+d_{\mathrm{e},67}).
\label{eq:gamma57}
\end{equation}
The triplet populations obey
\begin{subequations}\label{eq:first-order-triplet-populations}
\begin{align}
\dot p_5={}&k_{35}p_3+\gamma_{yz}p_6+\gamma_{xz}p_7
 -(k_z+\gamma_{zy}+\gamma_{zx})p_5+\Omega\operatorname{Im}(s_{57}),\\
\dot p_6={}&k_{36}p_3+\gamma_{zy}p_5+\gamma_{xy}p_7
 -(k_y+\gamma_{yx}+\gamma_{yz})p_6,\\
\dot p_7={}&k_{37}p_3+\gamma_{zx}p_5+\gamma_{yx}p_6
 -(k_x+\gamma_{xy}+\gamma_{xz})p_7-\Omega\operatorname{Im}(s_{57}).
\end{align}
\end{subequations}
A nonzero steady-state field requires the inversion $p_{3,\mathrm{ss}}-p_{2,\mathrm{ss}}=\kappa\Gamma_{32}/(2Ng_{32}^2)$, obtained by setting the derivatives in Eq.~\eqref{eq:first-order-cavity} to zero.

%\noindent\textbf{Numerical analysis}

The coupled differential equations shown above were obtained with the Julia package \texttt{QuantumCumulants.jl}~\cite{plankensteiner2022quantumcumulants} and integrated with \texttt{Rodas5} in \texttt{OrdinaryDiffEq.jl} for calculating the time evolution of the expectation values of the operators. %We solve for $\ln n$, where $n=|\alpha|^2$ is the coherent contribution to the photon number.
In terms of the initial conditions, all molecules were considered in $\lvert1\rangle$ and an initial cavity amplitude seed $\alpha(0)=10^{-50}$ was applied. All parameters used for numerical analysis can be found in \textbf{Supplementary Material}. %The main scans use relative and absolute tolerances of $10^{-9}$ and $10^{-14}$, respectively. We evaluate the optical response at $1~\mathrm{ms}$ and average the final populations from $0.95$ to $1.00~\mathrm{ms}$.

\noindent\textbf{Data availability} The data supporting the findings of this study are available from the corresponding author upon reasonable request.

\noindent\textbf{Code availability} The code supporting the findings of this study is available from the corresponding author upon reasonable request.

\noindent\textbf{Acknowledgements} H.W. acknowledges the support of the National Natural Science Foundation of China (No.~12574382), the Young Elite Scientists Sponsorship Program of the Beijing High Innovation Plan (Grant No.~20250800), Fundamental and Interdisciplinary Disciplines Breakthrough Plan of the Ministry of Education of China (JYB2025XDXM115), the Fundamental Research Funds for the Central Universities and the Beijing Institute of Technology Research Fund Program for Young Scholars (Grant No. XSQD-6120230016).

\noindent\textbf{Author contributions} M.Z. developed the model, performed the calculations, and wrote the manuscript. H.W. conceived the study, provided guidance on the theoretical framework, and contributed to data analysis. All authors contributed to revision of the manuscript.

\noindent\textbf{Competing interests} The authors declare no competing interests.

\noindent\textbf{Additional information} Correspondence and requests for materials should be addressed to Hao Wu.

%\bibliography{references,zotero-library}

%\input{main/SI}

\end{document}

\maketitle

\renewcommand{\thefigure}{S\arabic{figure}}
\renewcommand{\thetable}{S\arabic{table}}

\begin{figure}[p]
  \centering
  \includegraphics[width=\textwidth,height=0.64\textheight,keepaspectratio]{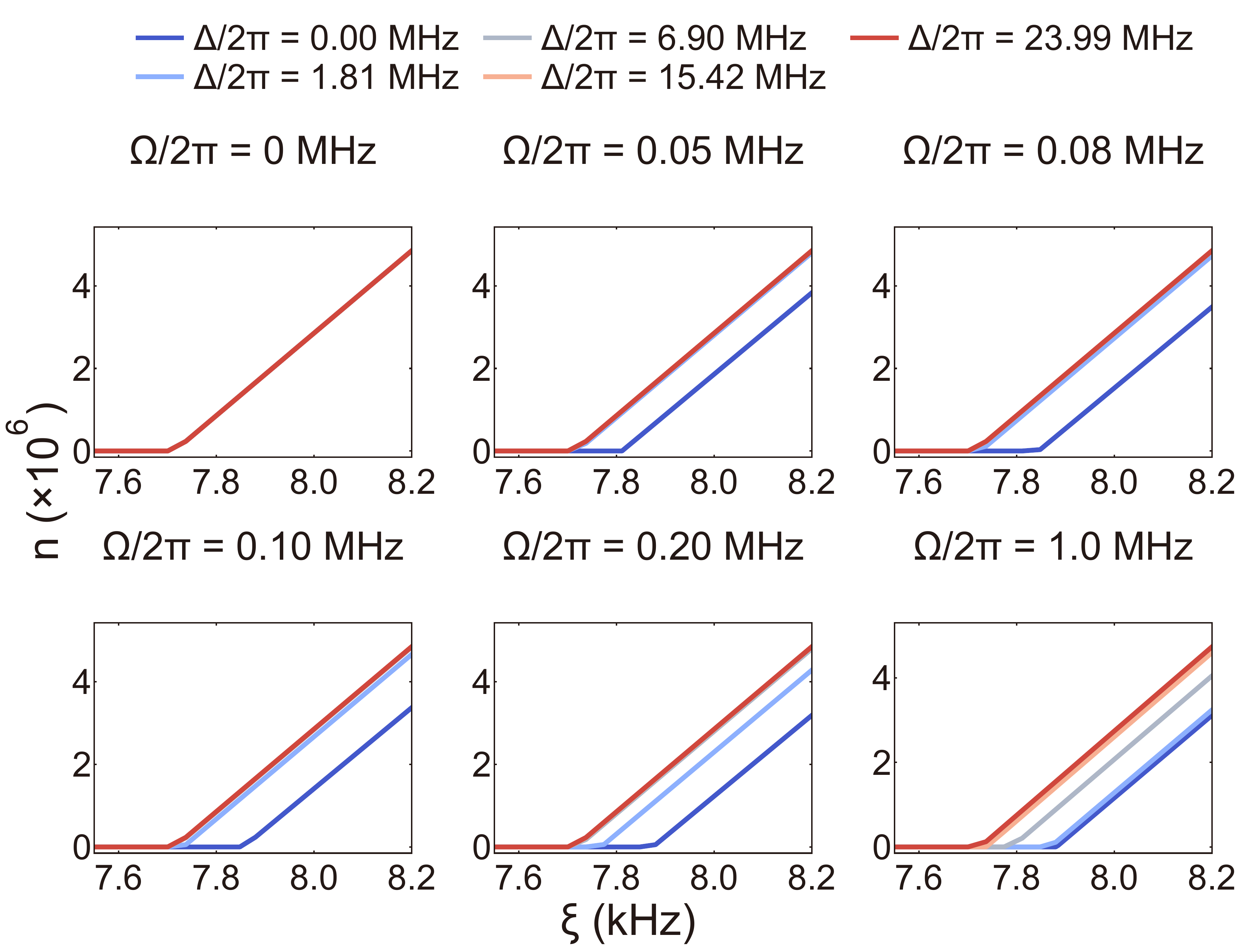}
  \caption{Dependence of pump-response curves on microwave drives without bias fields. The photon number $n$ at 1 ms is plotted against $\xi$.}
  \label{fig:S1}
\end{figure}
\clearpage

%\begin{figure}[p]
  %\centering
  %\includegraphics[width=\textwidth,height=0.64\textheight,keepaspectratio]{figures/figureS2.pdf}
%  \caption{Azimuthal cuts of the transition detuning for a field along the molecular $Z$ axis. At $\theta=0^\circ$, $\Delta/(2\pi)$ is plotted against $\phi$ for $B_0=0.40$, $1.20$ and $2.00~\mathrm{mT}$, from left to right. These cuts correspond to the maximum-shift orientation in main-text Fig.~2c. The detuning is constant at approximately $1.163$, $9.699$ and $23.995~\mathrm{MHz}$, respectively. The three panels have independent, narrowly spaced vertical scales; they do not represent finite azimuthal oscillations. With $\sin\theta=0$, the spin Hamiltonian loses its $\phi$ dependence, so all azimuthal coordinates describe the same field direction.}
  %\caption{Azimuthal cuts of the Zeeman shift of the $\lvert T_x\rangle\leftrightarrow\lvert T_z\rangle$ transition with a magnetic field applied along the molecular $Z$ axis. At $\theta=0^\circ$, $\Delta/(2\pi)$ is plotted against $\phi$ for $B_0=0.40$, $1.20$ and $2.00~\mathrm{mT}$, from left to right. These cuts correspond to the maximum-shift orientation in main-text Fig.~2c. The detuning is constant at approximately $1.163$, $9.699$ and $23.995~\mathrm{MHz}$, respectively. With $\sin\theta=0$, the spin Hamiltonian loses its $\phi$ dependence, so all azimuthal coordinates describe the same field direction.}
  %\label{fig:S2}
%\end{figure}
%\clearpage

\begin{figure}[p]
  \centering
  \includegraphics[width=\textwidth,height=0.64\textheight,keepaspectratio]{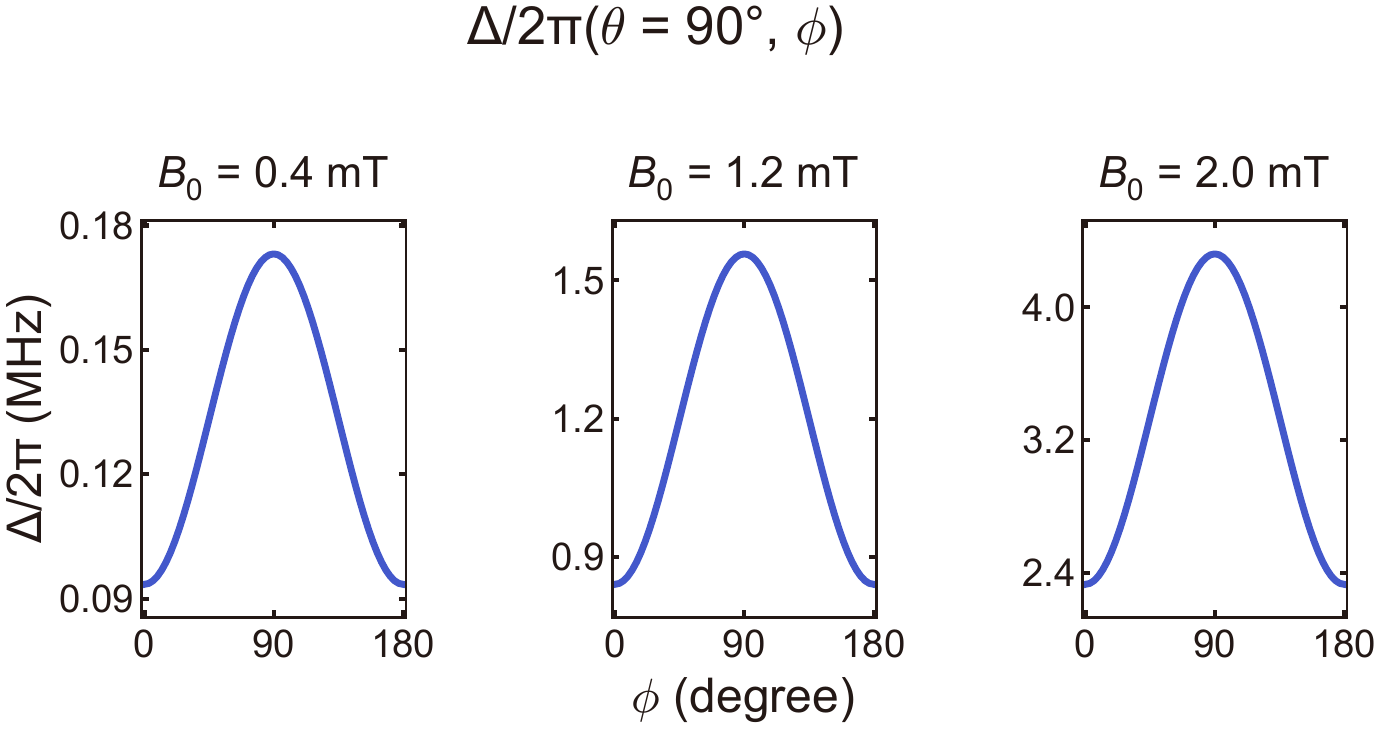}
%  \caption{Azimuthal cuts of the transition detuning for a field in the molecular $XY$ plane. The field strengths and panel order match Fig.~\ref{fig:S2}, but $\theta=90^\circ$. The independently scaled vertical axes resolve a finite azimuthal dependence: $\Delta/(2\pi)$ spans $0.09345$--$0.17314~\mathrm{MHz}$ at $0.40~\mathrm{mT}$, $0.84059$--$1.55751~\mathrm{MHz}$ at $1.20~\mathrm{mT}$ and $2.33237$--$4.32229~\mathrm{MHz}$ at $2.00~\mathrm{mT}$. The maxima occur at $\phi=90^\circ$ and the minima at $\phi=0^\circ$ and $180^\circ$. Unlike the axial cuts in Fig.~\ref{fig:S2}, these rotations change the physical field direction and the Zeeman matrix elements. The in-plane shifts remain below the axial shifts at the same field magnitude.}
  \caption{Azimuthal cuts of the Zeeman shift of the $\lvert T_x\rangle\leftrightarrow\lvert T_z\rangle$ transition with a magnetic field applied in the molecular $XY$ plane. %The field strengths and panel order match Fig.~\ref{fig:S2}, but $\theta=90^\circ$. 
  %\cogr{In these cuts,} $\Delta/(2\pi)$ spans $0.09345$--$0.17314~\mathrm{MHz}$ at $0.40~\mathrm{mT}$, $0.84059$--$1.55751~\mathrm{MHz}$ at $1.20~\mathrm{mT}$ and $2.33237$--$4.32229~\mathrm{MHz}$ at $2.00~\mathrm{mT}$. The maxima occur at $\phi=90^\circ$ and the minima at $\phi=0^\circ$ and $180^\circ$. %Unlike the axial cuts in Fig.~\ref{fig:S2}, these rotations change the physical field direction and the Zeeman matrix elements. The in-plane shifts remain below the axial shifts at the same field magnitude.
  }
  \label{fig:S3}
\end{figure}
\clearpage

\begin{figure}[p]
  \centering
  \includegraphics[width=\textwidth,height=0.64\textheight,keepaspectratio]{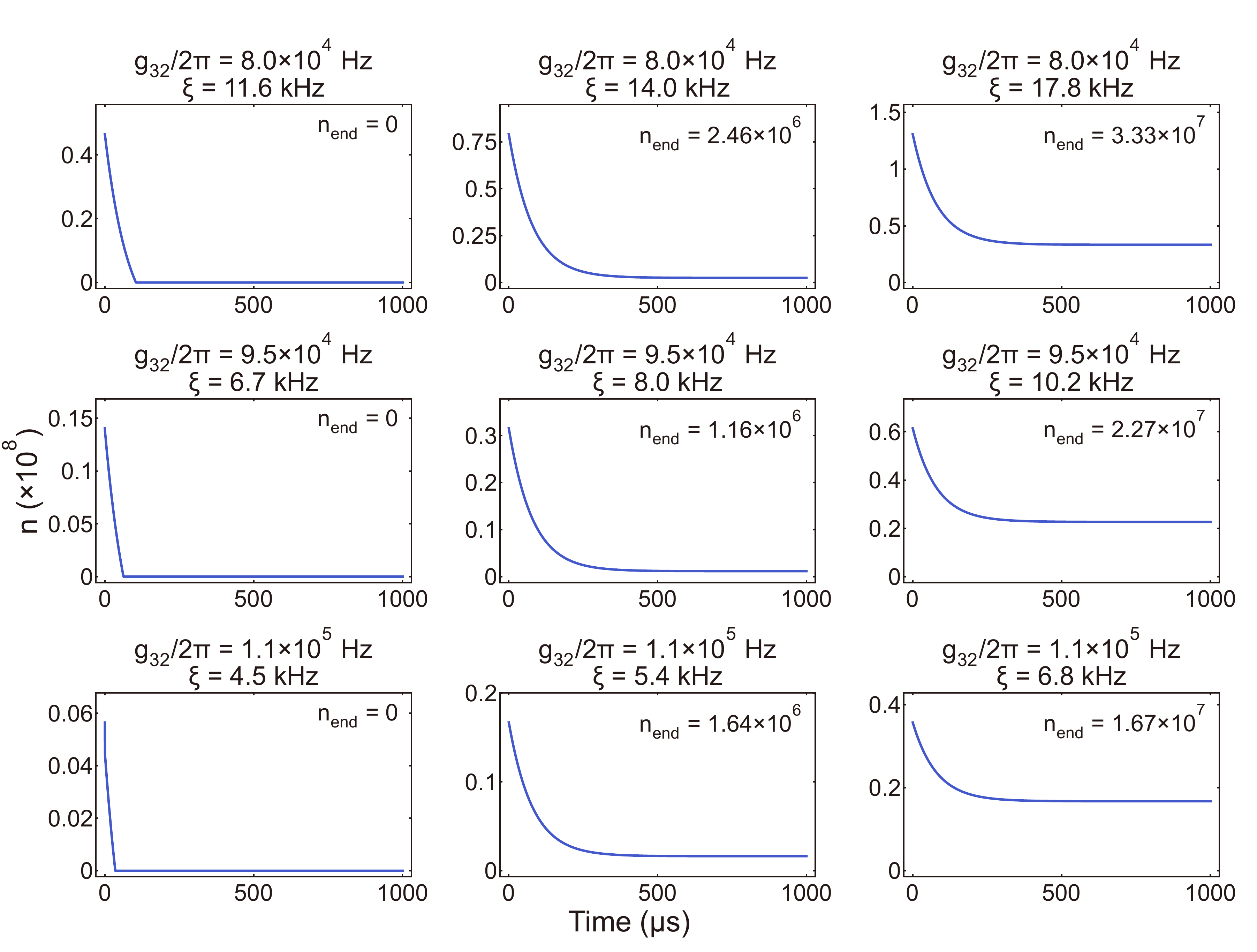}
  \caption{Dependence of the calculated photon numbers on optical coupling strength and pump rate. Time evolution of $n$ is obtained at $\Delta=0$ and $\Omega/(2\pi)=1.00~\mathrm{MHz}$. %Rows use $g_{32}=5.0\times10^{5}$, $6.0\times10^{5}$ and $7.0\times10^{5}~\mathrm{rad\,s^{-1}}$, displayed as $g_{32}/(2\pi)$ in hertz. 
  Left, middle and right columns correspond to the below-, near- and above-threshold pump conditions. %\cogr{pump rates of 0.85, 1.02 and 1.30 times the stationary threshold at each coupling, rounded to $0.1~\mathrm{kHz}$: $\xi=11.6$, $14.0$ and $17.8~\mathrm{kHz}$ for the first row, $6.7$, $8.0$ and $10.2~\mathrm{kHz}$ for the second and $4.5$, $5.4$ and $6.8~\mathrm{kHz}$ for the third. The corresponding thresholds, $13.7$, $7.88$ and $5.25~\mathrm{kHz}$, decrease with increasing coupling. At every coupling, the lowest pump rate generates a transient pulse but no endpoint field. The two higher pump rates retain $n=2.463\times10^{6}$ and $3.326\times10^{7}$ at $1~\mathrm{ms}$ for $g_{32}=5.0\times10^{5}~\mathrm{rad\,s^{-1}}$, $1.160\times10^{6}$ and $2.268\times10^{7}$ for $6.0\times10^{5}~\mathrm{rad\,s^{-1}}$, and $1.639\times10^{6}$ and $1.675\times10^{7}$ for $7.0\times10^{5}~\mathrm{rad\,s^{-1}}$. The three lowest-pump traces end at $n=0$.}
  }
  \label{fig:S4}
\end{figure}
\clearpage

\begin{figure}[p]
  \centering
  \includegraphics[width=\textwidth,height=0.64\textheight,keepaspectratio]{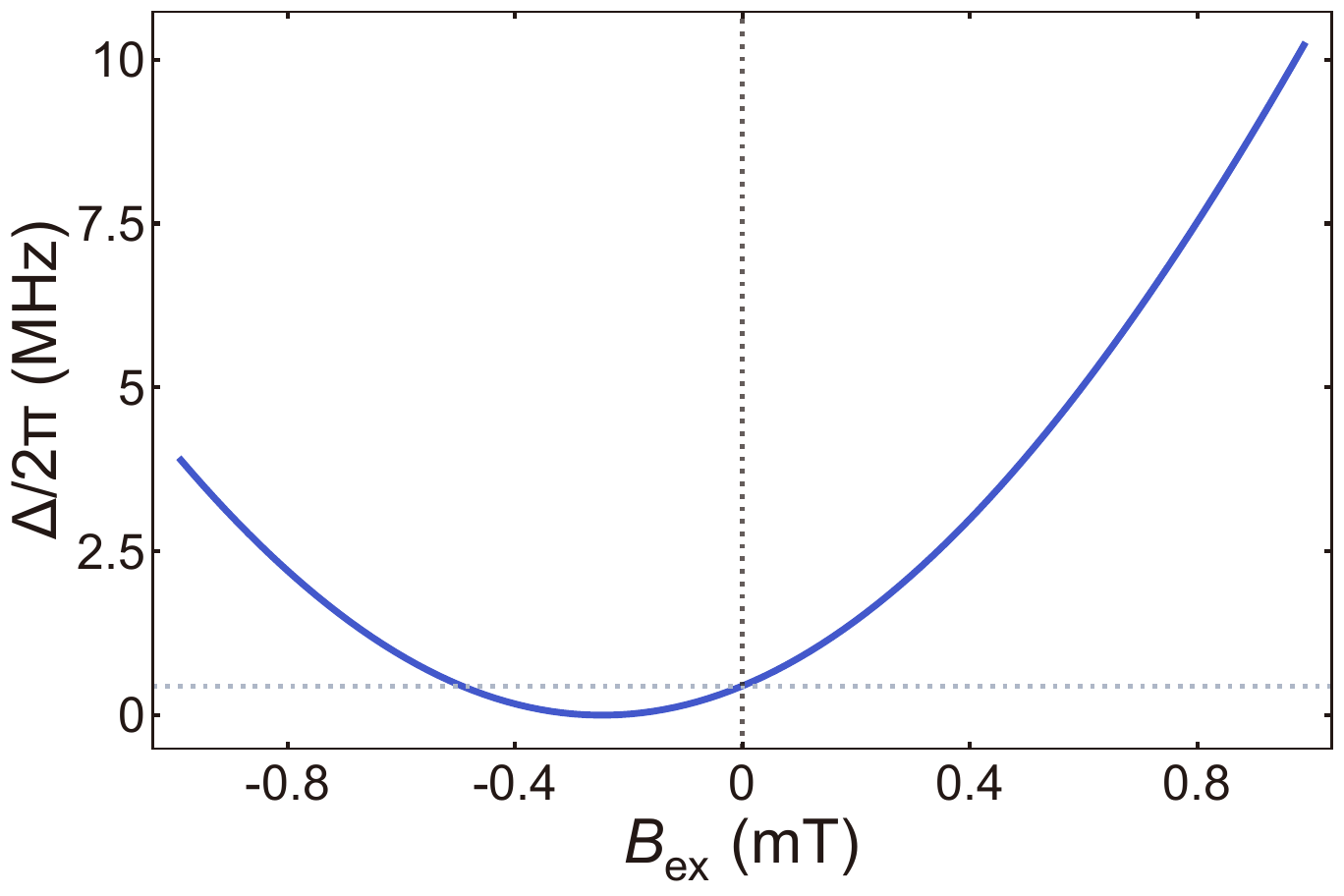}
  \caption{The test-field ($B_\textrm{ex}$)-induced Zeeman shift of the $\lvert T_x\rangle\leftrightarrow\lvert T_z\rangle$ transition under the optimal bias field. The horizontal dashed line indicates the optimal-bias-field-induced Zeeman shift. %The collinear total field is $B_{\mathrm{tot}}=B_0+B_{\mathrm{ex}}$ with \cogr{$B_0=0.247~\mathrm{mT}$}. The solid blue curve is the non-negative total detuning $\Delta_{\mathrm{tot}}/(2\pi)$ obtained by diagonalising the spin Hamiltonian. The dashed red curve is the signed change $\Delta_{\mathrm{ex}}/(2\pi)=(\Delta_{\mathrm{tot}}-\Delta_0)/(2\pi)$, with \cogr{$\Delta_0/(2\pi)=0.446~\mathrm{MHz}$} marked by the horizontal dotted line. The vertical dotted line marks $B_{\mathrm{ex}}=0$. At compensation, \cogr{$B_{\mathrm{ex}}=-0.247~\mathrm{mT}$}, the total field and total detuning vanish. Negative $\Delta_{\mathrm{ex}}$ denotes a reduction from the biased reference. The ODEs use $\Delta_{\mathrm{tot}}$.
  }
  \label{fig:S5}
\end{figure}
\clearpage

\begin{figure}[p]
  \centering
  \includegraphics[width=\textwidth,height=0.64\textheight,keepaspectratio]{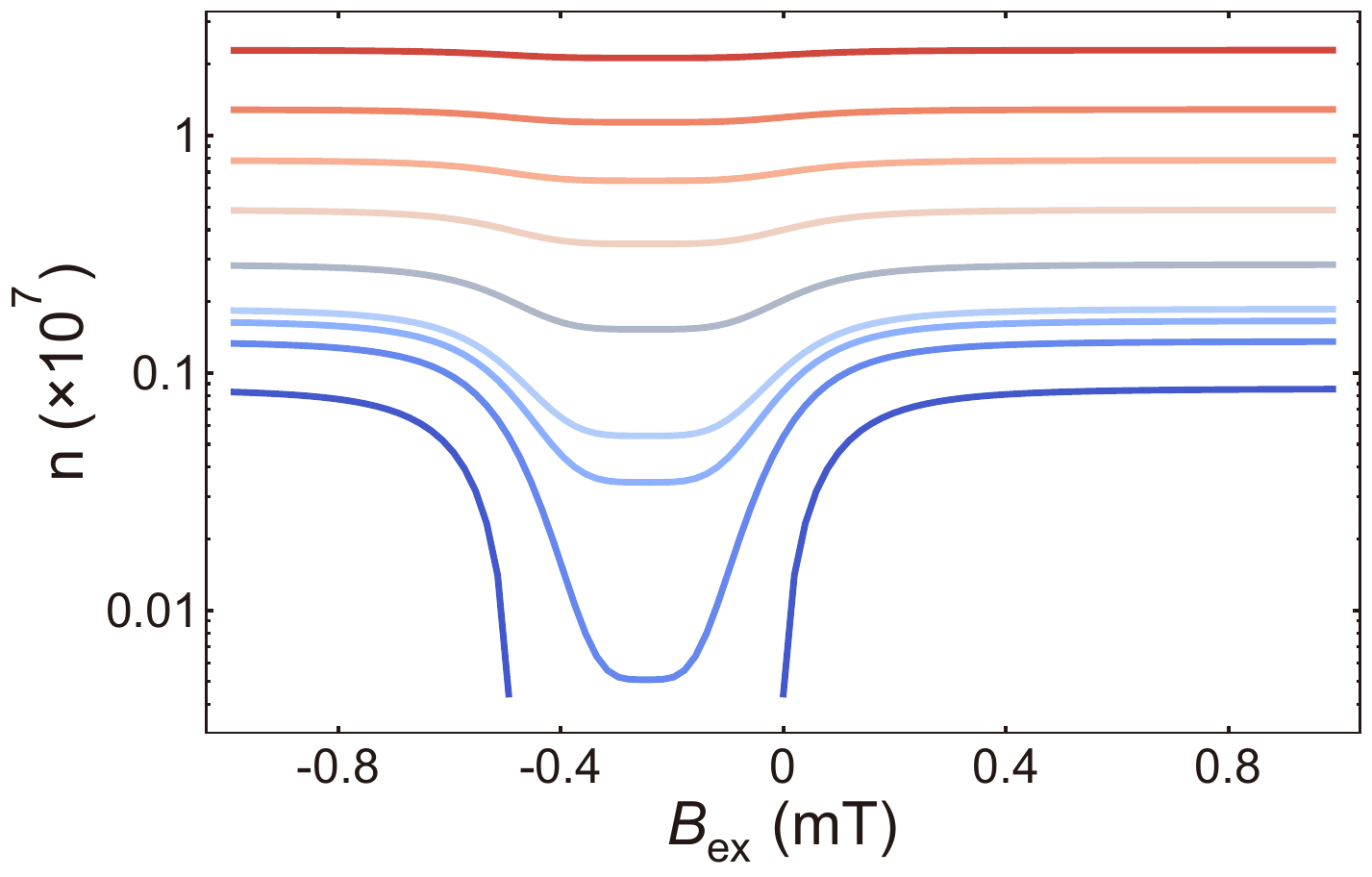}
  \caption{Dependence of the photon number $n$ on the test field $B_\textrm{ex}$ with different pump rates lasting 1 ms at the optimal conditions. Colours identify $\xi=7.8$, $7.85$, $7.88$, $7.9$, $8.0$, $8.2$, $8.5$, $9.0$ and $10.0~\mathrm{kHz}$, from blue to red. %curves spanning the regime of main-text Fig.~4\cogr{a} and extending to higher pump rates. The endpoint $n=|\langle\hat a(1~\mathrm{ms})\rangle|^2$ is plotted on a logarithmic vertical axis against $B_{\mathrm{ex}}$ at \cogr{$B_0=0.247~\mathrm{mT}$ and $\Omega/(2\pi)=0.08~\mathrm{MHz}$}. Colours identify \cogr{$\xi=7.8$, $7.85$, $7.88$, $7.9$, $8.0$, $8.2$, $8.5$, $9.0$ and $10.0~\mathrm{kHz}$, from blue to red}. \cogr{The highest three pump rates lie above the $\xi$ range of the heatmap in main-text Fig.~4a.} The photon-number minima lie near compensation, $B_{\mathrm{ex}}=$\cogr{$-0.247~\mathrm{mT}$}. \cogr{At $7.8~\mathrm{kHz}$, $n=0$ for $-0.474\leq B_{\mathrm{ex}}\leq-0.020~\mathrm{mT}$, which cannot be shown on the logarithmic axis. The $7.85~\mathrm{kHz}$} curve retains a finite endpoint field despite the largest relative suppression. Increasing $\xi$ raises the photon number and reduces the fractional dip without moving the compensation condition. The signed contrast in main-text Fig.~4\cogr{b} \cogr{is obtained from these curves as} $(n-n_{\mathrm{ref}})/(n+n_{\mathrm{ref}})$, with $n_{\mathrm{ref}}$ evaluated at $B_{\mathrm{ex}}=0$ at the same pump rate. The same photon-number curves underlie the sensitivity in main-text Fig.~4\cogr{c}, whose minima occur on the flanks, where $|\partial n/\partial B_{\mathrm{ex}}|/\sqrt n$ is largest, rather than at the photon-number minima.
  }
  \label{fig:S6}
\end{figure}
\clearpage

\begin{figure}[p]
  \centering
  \includegraphics[width=\textwidth,height=0.64\textheight,keepaspectratio]{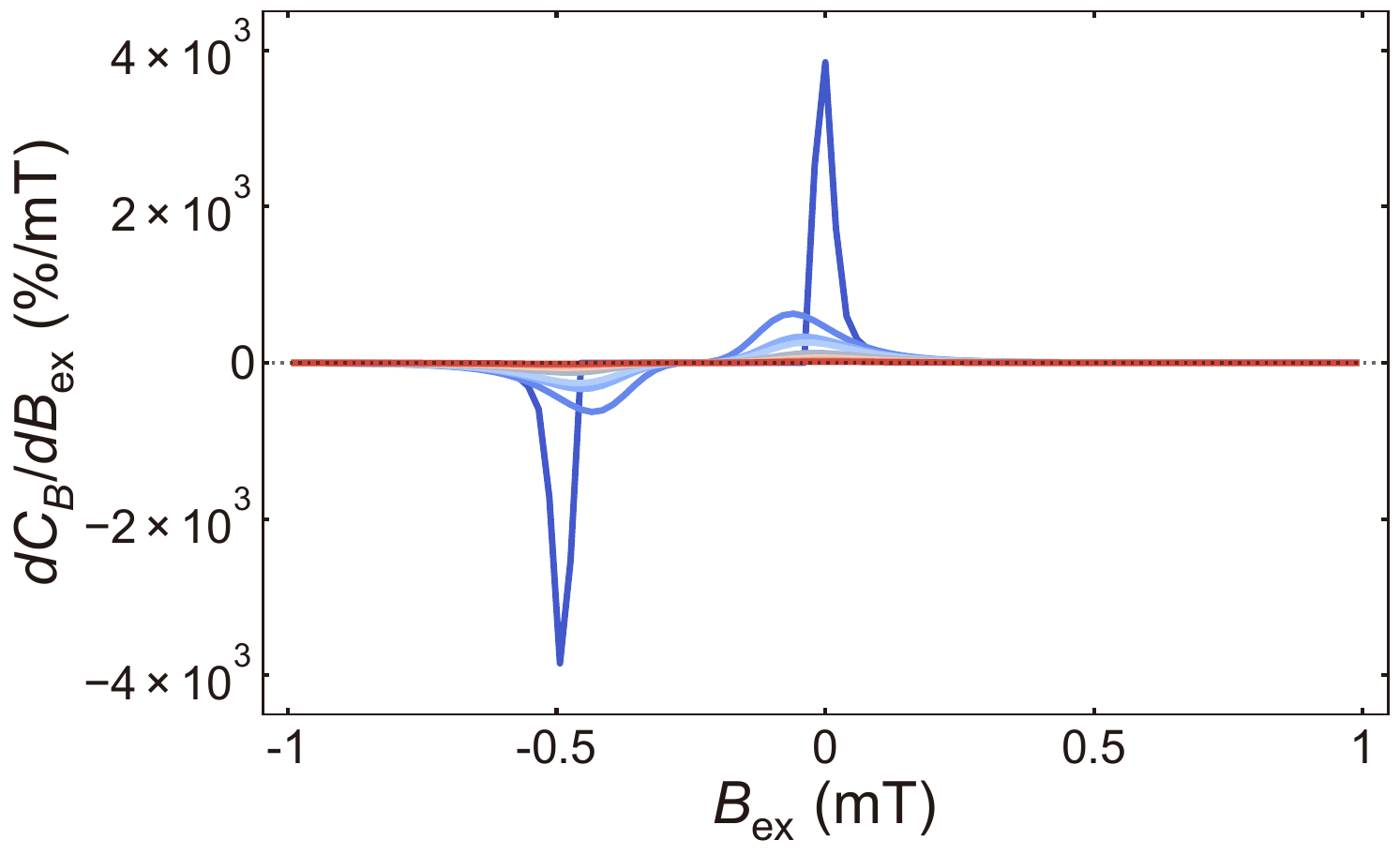}
%  \caption{Fixed-pump photon-number curves spanning the regime of main-text Fig.~4c and extending to higher pump rates. The endpoint $n=|\langle\hat a(1~\mathrm{ms})\rangle|^2$ is plotted on a logarithmic vertical axis against $B_{\mathrm{ex}}$ at $B_0=0.275~\mathrm{mT}$ and $\Omega/(2\pi)=0.10~\mathrm{MHz}$. Colours identify $\xi=0.350$, $0.400$, $0.600$, $0.800$, $1.000$ and $5.000~\mathrm{MHz}$. These curves are evaluated at the stated pump rates; the last two lie above the heatmap range. The photon-number minima lie near compensation, $B_{\mathrm{ex}}=-0.275~\mathrm{mT}$. The $0.350~\mathrm{MHz}$ curve retains a finite endpoint field despite the largest relative suppression. Increasing $\xi$ raises the photon number and reduces the fractional dip without moving the compensation condition. The plotted quantity is unnormalised $n$; the signed contrast in main-text Fig.~4d instead uses $(n-n_{\mathrm{ref}})/(n+n_{\mathrm{ref}})$, with $n_{\mathrm{ref}}$ evaluated at $B_{\mathrm{ex}}=0$ at the same pump rate. The same photon-number curves underlie the sensitivity in main-text Fig.~4e, whose minima occur on the flanks, where $|\partial n/\partial B_{\mathrm{ex}}|/\sqrt n$ is largest, rather than at the photon-number minima.}
  \caption{At the optimal conditions, the field derivative of the optical readout contrast $C_\textit{B}$ for different pump rates aligned with Fig.~\ref{fig:S6}. %$\mathrm{d}C_B/\mathrm{d}B_{\mathrm{ex}}$ is plotted in percent per millitesla against $B_{\mathrm{ex}}$ at $B_0=0.247~\mathrm{mT}$ and $\Omega/(2\pi)=0.08~\mathrm{MHz}$, for the pump rates and colours of Fig.~\ref{fig:S6}. It is obtained from $100C_B$ (main-text Fig.~4b) by three-point centred differences on the $19.75~\mu\mathrm{T}$ field grid, with one-sided differences at the scan ends. The largest derivative decreases from $3.85\times10^{3}~\%/\mathrm{mT}$ at $\xi=7.8~\mathrm{kHz}$ to $14.3~\%/\mathrm{mT}$ at $10.0~\mathrm{kHz}$. Because $n$ is even in $B_{\mathrm{tot}}$, the derivative changes sign under reflection about compensation, $B_{\mathrm{ex}}=-0.247~\mathrm{mT}$.
  }
  \label{fig:S7}
\end{figure}
\clearpage

\begin{table}[p]
%  \caption{Definitions and values of the model parameters. The triplet-state mapping is $\lvert5\rangle\equiv\lvert T_z\rangle$, $\lvert6\rangle\equiv\lvert T_y\rangle$, and $\lvert7\rangle\equiv\lvert T_x\rangle$. The molecular count and kinetic parameterisation are adopted from the Pc:Ptp spin-refrigeration model~\cite{wuBenchTopCoolingMicrowave2021}; $g_{32}$ and $\kappa$ specify the optical coupling and cavity loss used in the present photon-number calculations.}
  \caption{Definitions, values and sources of the model parameters. %The triplet-state mapping is $\lvert5\rangle\equiv\lvert T_z\rangle$, $\lvert6\rangle\equiv\lvert T_y\rangle$, and $\lvert7\rangle\equiv\lvert T_x\rangle$. \cogr{The rates $k_x$, $k_y$, $k_z$, $\gamma_{xy}$, $\gamma_{yz}$, $\gamma_{xz}$ and $d_{\mathrm{e},ij}$ are those fitted for the Ce:YAG-pumped Pc:Ptp maser in Ref.~\cite{wuRoomTemperatureQuasiContinuousWavePentacene2020}. Ref.~\cite{wuUnravelingRoomTemperatureSpin2019} reports different zero-field values of $k_x$, $k_y$ and $\gamma_{yz}$ measured with 590-nm pumping.}
  }
  \label{tab:model-parameters}
  \small
  \renewcommand{\arraystretch}{1.08}
  \begin{tabularx}{\textwidth}{@{}lXll@{}}
    \toprule
    Symbol & Definition & Value & Ref. \\
    \midrule
    $N$ & Number of pentacene molecules & $4.0\times10^{15}$ & -- \\
    $g_{32}$ & Optical coupling strength for the $\lvert3\rangle\leftrightarrow\lvert2\rangle$ transition & $6.0\times10^{5}\ \mathrm{rad\,s^{-1}}$ & -- \\
%    $\kappa$ & Cavity photon-loss rate & $1.0\times10^{12}\ \mathrm{s^{-1}}$ \\
    $\kappa$ & Cavity photon-loss rate & $2.943\times10^{11}\ \mathrm{rad\,s^{-1}}$ & \cite{zhangRoomTemperatureSelfCavityLasing2025} \\
    $k_{43}$ & Relaxation rate from $\lvert 4\rangle$ to $\lvert 3\rangle$ & $1.0\times10^{12}\ \mathrm{s}^{-1}$ & \cite{wuSimultaneousCoherentRadiation2023} \\
    $A_{32}$ & Spontaneous-emission rate from $\lvert 3\rangle$ to $\lvert 2\rangle$ & $4.2\times10^{7}\ \mathrm{s}^{-1}$ & \cite{wuRoomTemperatureQuasiContinuousWavePentacene2020} \\
    $k_{21}$ & Relaxation rate from $\lvert 2\rangle$ to $\lvert 1\rangle$ & $1.0\times10^{12}\ \mathrm{s}^{-1}$ & \cite{wuSimultaneousCoherentRadiation2023} \\
    $k_{35}$ & Intersystem-crossing rate from $\lvert 3\rangle$ to $\lvert 5\rangle\equiv\lvert T_z\rangle$ & $5.52\times10^{6}\ \mathrm{s}^{-1}$ & \cite{wuRoomTemperatureQuasiContinuousWavePentacene2020,sloop1981electron} \\
    $k_{36}$ & Intersystem-crossing rate from $\lvert 3\rangle$ to $\lvert 6\rangle\equiv\lvert T_y\rangle$ & $1.104\times10^{7}\ \mathrm{s}^{-1}$ & \cite{wuRoomTemperatureQuasiContinuousWavePentacene2020,sloop1981electron} \\
    $k_{37}$ & Intersystem-crossing rate from $\lvert 3\rangle$ to $\lvert 7\rangle\equiv\lvert T_x\rangle$ & $5.244\times10^{7}\ \mathrm{s}^{-1}$ & \cite{wuRoomTemperatureQuasiContinuousWavePentacene2020,sloop1981electron} \\
    $k_x$ & Decay rate from $\lvert T_x\rangle\equiv\lvert 7\rangle$ to $\lvert 1\rangle$; $k_{71}\equiv k_x$ & $2.2\times10^{4}\ \mathrm{s}^{-1}$ & \cite{wuRoomTemperatureQuasiContinuousWavePentacene2020} \\
    $k_y$ & Decay rate from $\lvert T_y\rangle\equiv\lvert 6\rangle$ to $\lvert 1\rangle$; $k_{61}\equiv k_y$ & $1.4\times10^{4}\ \mathrm{s}^{-1}$ & \cite{wuRoomTemperatureQuasiContinuousWavePentacene2020} \\
    $k_z$ & Decay rate from $\lvert T_z\rangle\equiv\lvert 5\rangle$ to $\lvert 1\rangle$; $k_{51}\equiv k_z$ & $0.2\times10^{4}\ \mathrm{s}^{-1}$ & \cite{wuRoomTemperatureQuasiContinuousWavePentacene2020} \\
    $\gamma_{xy}=\gamma_{yx}$ & Spin--lattice relaxation between $\lvert T_x\rangle\equiv\lvert 7\rangle$ and $\lvert T_y\rangle\equiv\lvert 6\rangle$ & $0.4\times10^{4}\ \mathrm{s}^{-1}$ & \cite{wuRoomTemperatureQuasiContinuousWavePentacene2020} \\
    $\gamma_{yz}=\gamma_{zy}$ & Spin--lattice relaxation between $\lvert T_y\rangle\equiv\lvert 6\rangle$ and $\lvert T_z\rangle\equiv\lvert 5\rangle$ & $2.8\times10^{4}\ \mathrm{s}^{-1}$ & \cite{wuRoomTemperatureQuasiContinuousWavePentacene2020} \\
    $\gamma_{xz}=\gamma_{zx}$ & Spin--lattice relaxation between $\lvert T_x\rangle\equiv\lvert 7\rangle$ and $\lvert T_z\rangle\equiv\lvert 5\rangle$ & $1.1\times10^{4}\ \mathrm{s}^{-1}$ & \cite{wuRoomTemperatureQuasiContinuousWavePentacene2020} \\
    $d_{\mathrm{e},56}$ & Spin dephasing parameter  & $1.1\times10^{6}\ \mathrm{s}^{-1}$ & \cite{wuRoomTemperatureQuasiContinuousWavePentacene2020,wuTheoreticalStudySuperradiant2024} \\
    $d_{\mathrm{e},57}$ & Spin dephasing parameter  & $1.1\times10^{6}\ \mathrm{s}^{-1}$ & \cite{wuRoomTemperatureQuasiContinuousWavePentacene2020,wuTheoreticalStudySuperradiant2024} \\
    $d_{\mathrm{e},67}$ & Spin dephasing parameter  & $1.1\times10^{6}\ \mathrm{s}^{-1}$ & \cite{wuRoomTemperatureQuasiContinuousWavePentacene2020,wuTheoreticalStudySuperradiant2024} \\
    \bottomrule
  \end{tabularx}
  \par\smallskip
\end{table}

\clearpage
%\bibliographystyle{unsrt}
%\bibliography{references}